\documentclass[twocolumn,floatfix,superscriptaddress,aps,prc,nofootinbib]{revtex4-2}
\usepackage[colorlinks=true,linktocpage=true,linkcolor=blue,citecolor=blue,allcolors=blue]{hyperref}
\usepackage[utf8]{inputenc}
\usepackage{indentfirst}
\usepackage{xcolor}
\usepackage{amsmath}
\usepackage{mathtools}
\usepackage{amssymb}
\usepackage[english]{babel}
\usepackage{microtype}

\begin{document}

\title{
First-order phase transition and universal cumulant ratios in a finite system
}

\author{Jean Guma De La Vega}
\affiliation{Physics Department, University of Houston, Houston, TX 77204, USA}

\author{Roman Poberezhniuk}
\affiliation{Physics Department, University of Houston, Houston, TX 77204, USA}
\affiliation{Bogolyubov Institute for Theoretical Physics, 03680 Kyiv, Ukraine}

\author{Volodymyr Vovchenko}
\affiliation{Physics Department, University of Houston, Houston, TX 77204, USA}

\begin{abstract}
We study equilibrium thermodynamics and particle number fluctuations in a finite subsystem of fixed volume coupled to an infinite reservoir, using the van der Waals model as an illustration.
The finite volume smooths out the nonanalyticities associated with the phase transition and the equilibrium isotherms approach the Maxwell plateau as the volume increases, eliminating the need for the Maxwell construction.
However, in the coexistence region, the multiplicity distribution develops separated gas-like and liquid-like peaks,
and this bimodality allows us to define proxies for the coexistence line in finite volume.
We then derive an exact all-order decomposition of particle number cumulants in the grand-canonical ensemble into a Bernoulli (two-state) structure associated with fluctuating phase composition and contributions from fluctuations within each phase.
We find several cumulant combinations that approach universal values in the large volume limit, namely the combination $\Lambda \equiv \kappa_4/\kappa_2^2 - (\kappa_3/\kappa_2^{3/2})^2$ approaches $-2$ whenever both phases retain nonvanishing probability while the standardized cumulant ratios approach the universal two-state limits $\kappa_4/\kappa_2^2 \to -2$ and $\kappa_6/\kappa_2^3 \to 16$ along the finite-volume coexistence line, where the two phases are equally probable.
A strongly negative kurtosis thus accompanies two-state fluctuations at first-order coexistence in a finite system and does not necessarily signal proximity to the critical point.
Existing measurements of proton and net-proton cumulants in central Au+Au collisions at $\sqrt{s_{\rm NN}}$ from $2.4$ to $200$~GeV give $|\Lambda| < 0.1$ in the experimental acceptance.
\end{abstract}


\maketitle

\section{Introduction}
\label{sec:intro}

Event-by-event fluctuations of conserved charges are central observables in the search for the QCD critical point and the associated first-order phase transition in heavy-ion collisions~\cite{Stephanov:2008qz,Stephanov:2011pb,Bzdak:2019pkr}.
High-order cumulants of (net-)proton multiplicity distributions have been measured in the RHIC beam energy scan~\cite{STAR:2020tga,STAR:2021fge,STAR:2025zdq,STAR:2022vlo,STAR:2025ydk} and at lower collision energies by HADES~\cite{HADES:2020wpc}.
The interpretation of these data requires control over effects that make the measured cumulants deviate from the grand-canonical susceptibilities, among them exact charge conservation~\cite{Bzdak:2012an,Vovchenko:2020tsr}, finite acceptance~\cite{Bzdak:2012ab,Savchuk:2019xfg}, volume fluctuations~\cite{Gorenstein:2011vq,Skokov:2012ds}, and the finite size of the created system.

In the thermodynamic limit a first-order phase transition appears as a nonanalyticity in the equation of state.
In mean-field descriptions, the mixed phase is then obtained via the Maxwell construction.
The system created in a heavy-ion collision is, however, finite, and the partition function of a finite system is analytic, so the transition is smoothed out.
Bimodality of event distributions has been proposed both as a generalized definition of first-order transitions in finite systems~\cite{Chomaz:2000kz} and as an experimental signature~\cite{Chomaz:2003dz,INDRA:2006rlq,Borderie:2019fii} of the nuclear liquid-gas transition~\cite{Pochodzalla:1995xy} in multifragmentation reactions.

In statistical mechanics, the order-parameter distribution of a finite system near a first-order transition between two phases is bimodal,
and its description as a superposition of two Gaussian peaks goes back to Refs.~\cite{Binder:1981,Binder:1984llk,Challa:1986}.
The finite-volume analog of the transition point is then located either by equal peak heights~\cite{Lee:1990ti} or by equal phase weights~\cite{BorgsJanke:1992}.
The equal-weights criterion is standard for locating liquid-gas coexistence in grand-canonical simulations~\cite{Wilding:1995}.

In the heavy-ion context, cumulants of two-component multiplicity distributions were analyzed in Refs.~\cite{Bzdak:2018uhv,Bzdak:2018axe}.
Reference~\cite{Bzdak:2018uhv} also showed that the multiplicity distribution in a fixed volume of the van der Waals model, embedded in a heat bath at fixed chemical potential, becomes bimodal near the coexistence line and may leave a characteristic imprint in factorial cumulants of particle number distributions.
Measured proton number fluctuations have been related to the nuclear liquid-gas transition and its critical point in calculations for infinite matter~\cite{Vovchenko:2017ayq,Xu:2023vxy,Recchi:2026sgo}.
Finite-size scaling of the chiral transition was discussed in Ref.~\cite{Palhares:2009tf}, and finite-size effects on baryon-number fluctuations have recently been studied in Ref.~\cite{Kovacs:2025gct}.
Molecular dynamics simulations of finite interacting systems have quantified particle number fluctuations in the mixed phase~\cite{Kuznietsov:2023iyu} and near the critical point~\cite{Kuznietsov:2025zvv}.

In the present work we isolate finite-size effects on particle number fluctuations near a first-order phase transition and its critical point.
We consider a finite subsystem of fixed volume $V$ that exchanges particles with an infinite reservoir, which is the infinite-reservoir limit of the ensemble introduced in Ref.~\cite{Poberezhnyuk:2020ayn}.
In this limit, global charge conservation effects vanish, while finite-volume effects remain.
The complementary regime, in which the subsystem and the reservoir grow together at fixed volume fraction, is described in a pure phase by the subensemble acceptance method~\cite{Vovchenko:2020tsr,Poberezhnyuk:2020ayn}.
In this work, we use the classical van der Waals (vdW) model as an example.
The finite-size smoothing of its phase transition and critical point has also been analyzed at fixed particle number in the isothermal-isobaric ensemble~\cite{An:2025kaw}, where the fluctuating variable is the volume.

At finite volume the grand-canonical sum retains both gas-like and liquid-like configurations.
The multiplicity distribution can then become bimodal, and the pressure isotherms approach the Maxwell plateau in the thermodynamic limit~\cite{FriedliVelenik:2017}.
The same distribution gives the cumulants of any order, which the Maxwell construction does not provide.
We derive an exact decomposition of these cumulants, valid at all orders, into a universal Bernoulli structure in the phase weights and model-dependent intra-peak contributions, and obtain the finite-volume spinodal in closed form, together with the leading finite-size shifts of the critical point.
For large volumes $\kappa_4/\kappa_2^2 \to -2$ and $\kappa_6/\kappa_2^3 \to 16$ on the equal-weights coexistence locus, independently of the equation of state.
The value $-2$ of $\kappa_4/\kappa_2^2$ is known for two peaks of equal weight~\cite{Binder:1981,Binder:1984llk,Stephanov:2011pb,Kovacs:2025gct} and corresponds to $B_4=1$ for the Binder cumulant $B_4\equiv\kappa_4/\kappa_2^2+3$, which is used in lattice QCD to determine the order of the transition~\cite{deForcrand:2003vyj,Ejiri:2007ga}.
The combination $\Lambda \equiv \kappa_4/\kappa_2^2 - (\kappa_3/\kappa_2^{3/2})^2$ approaches $-2$ at any nonvanishing phase weights.
Away from the critical point, a strongly negative kurtosis along the coexistence line arises from fluctuations of the phase composition and does not require critical fluctuations.

The paper is organized as follows.
Section~\ref{sec:model} formulates the finite-volume grand-canonical ensemble and introduces the vdW model and its equation of state.
Section~\ref{sec:coexistence} introduces the finite-volume coexistence criterion and the corresponding binodals, determines the finite-volume spinodal and critical point, and combines them into the finite-volume phase diagram.
Section~\ref{sec:fluctuations} presents the results for particle number fluctuations.
A summary is given in Sec.~\ref{sec:summary}.
The Bernoulli decomposition is derived in Appendix~\ref{app:bernoulli}, and the Landau form of the finite-volume weight near the critical point is derived for the vdW model in Appendix~\ref{app:landau}.

\begin{figure*}
\includegraphics[width=.49\textwidth]{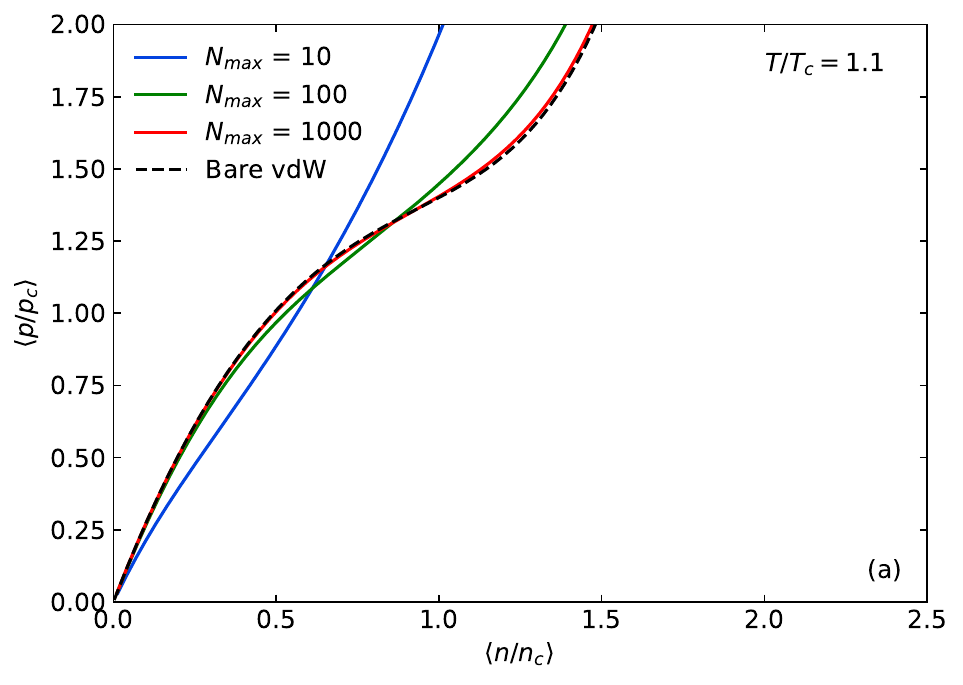}
\includegraphics[width=.49\textwidth]{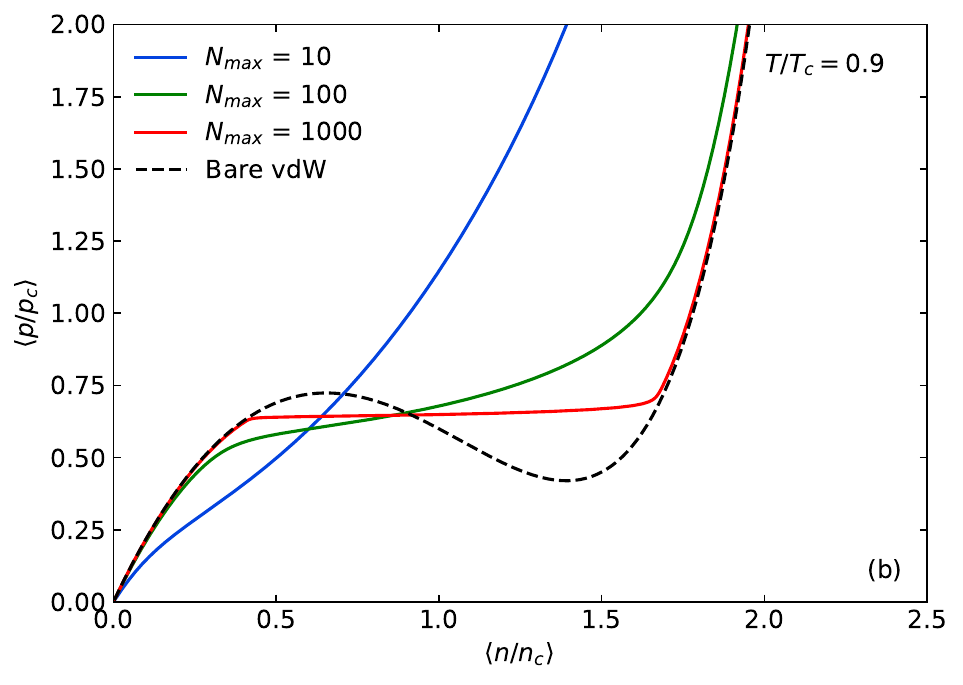}
\caption{\label{fig:p-n}
Reduced pressure as a function of reduced density in (a) the supercritical region ($\tilde T \equiv T/T_c = 1.1$) and in (b) the subcritical region ($\tilde T = 0.9$), for $N_{\rm max}=10$, $10^2$, and $10^3$.
The dashed curves show the bare vdW isotherm, which is the thermodynamic limit in (a) but not in (b), where the finite-volume isotherms instead approach the Maxwell-constructed plateau.
}
\end{figure*}

\begin{figure}
\includegraphics[width=\columnwidth]{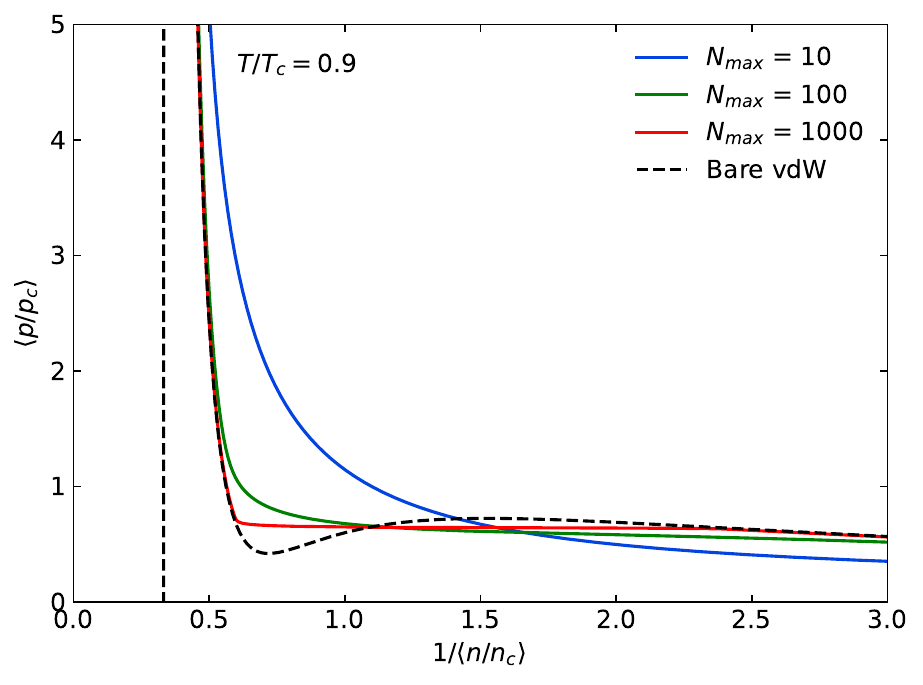}
\caption{\label{fig:p-v} Reduced pressure as a function of reduced volume at $\tilde T \equiv T/T_c = 0.9$, for $N_{\rm max}=10$, $10^2$, and $10^3$.
The dashed curve shows the bare vdW isotherm, and the vertical dashed line marks its packing asymptote $\tilde v = 1/3$.}
\end{figure}

\section{Finite-volume grand-canonical ensemble}
\label{sec:model}

We consider a finite interacting subsystem of fixed volume $V$ coupled to an \emph{infinite} reservoir.
The infinite reservoir maintains a fixed temperature $T$ and chemical potential $\mu_0$ while exchanging energy and particles with the subsystem.

We neglect all interactions at the interface, i.e.\ between particles in the subsystem and in the reservoir.\footnote{When the range of the interactions is much shorter than the size of the subsystem, the energy of the neglected interactions is a surface term, so that this approximation amounts to neglecting surface effects.
The universal cumulant ratios of Sec.~\ref{sec:universal} do not depend on this approximation: they rely only on the two-peak structure of the multiplicity distribution, which also arises without it (see Sec.~\ref{sec:applicability}).}
The probability of $N$ particles in the subsystem is then
\begin{equation}
P(N)\propto Z_{\rm ce}(V,T,N)\,Z_{\rm ce}(V_0\!-\!V,T,N_0\!-\!N)\,,
\label{eq:product}
\end{equation}
where $Z_{\rm ce}(V,T,N)$ is the canonical partition function of $N$ particles in the volume $V$, and $V_0$ and $N_0$ are the total volume and particle number of the combined system.

For an infinite reservoir, $V_0\to\infty$ at fixed $N_0/V_0$, its free energy $F_0(N_0\!-\!N)=-T\ln Z_{\rm ce}(V_0\!-\!V,T,N_0\!-\!N)$ can be expanded to linear order in $N$~\cite{Poberezhnyuk:2020ayn}, $F_0(N_0\!-\!N)\simeq F_0(N_0)-\mu_0 N$, giving
\begin{equation}
Z_{\rm ce}(V_0\!-\!V,T,N_0\!-\!N)\propto e^{\mu_0 N/T},
\end{equation}
where $\mu_0 \equiv \left(\partial F_0/\partial N_0\right)_{V_0,T}$ is the chemical potential of the reservoir. The proportionality constant is $N$-independent and cancels in normalized probabilities. The subsystem is therefore described by the (unnormalized) weight
\begin{equation}
W(N;V,T,\mu_0)\equiv e^{\mu_0 N/T}\, Z_{\rm ce}(V,T,N),
\label{eq:weight}
\end{equation}
which defines the grand-canonical partition function and the normalized multiplicity distribution,
\begin{equation}
\Xi=\sum_{N} W(N)\,,
\qquad
P(N;V,T,\mu_0)=\frac{W(N)}{\Xi}\,.
\label{eq:PN_def}
\end{equation}

These relations hold for any $Z_{\rm ce}$.
As an example we use the classical vdW model~\cite{GNS,Vovchenko:2015vxa}, whose canonical partition function is
\begin{equation}
Z_{\rm ce}(V,T,N)
=
\frac{\bigl[\varphi(T)\bigr]^N}{N!}\,(V-bN)^N
e^{aN^2/(VT)}\,
\theta(V-bN),
\label{eq:Zce_vdw}
\end{equation}
where $\varphi(T)$ is the single-particle thermal factor, $a$ and $b$ are, respectively, the attractive and excluded-volume parameters, and the step function enforces the excluded-volume constraint $V-bN>0$, i.e.\ $N<N_{\rm max}\equiv V/b$.

In the classical vdW model the thermal factor enters only through the combination $e^{\mu_0/T}\, b\,\varphi(T)$, cf.~Eqs.~(\ref{eq:Zce_vdw}) and~(\ref{eq:weight}).
It is therefore convenient to absorb $\varphi(T)$ into a shifted (effective) chemical potential. We define
\begin{equation}
\mu_0^{\rm eff}(T,\mu_0)\equiv \mu_0 + T\ln\!\big[b\,\varphi(T)\big]\, .
\label{eq:mueff}
\end{equation}
In the following we use $\mu_0^{\rm eff}$ as the parameter that controls the mean particle number density.

The subsystem volume enters only through $N_{\rm max}=V/b$,
which need not be an integer.
The multiplicity takes the integer values $N<N_{\rm max}$.
We present results for integer $N_{\rm max}$, for which these are $N=0,1,\dots,N_{\rm max}-1$, cf.~Eq.~(\ref{eq:Zce_vdw}).

The bulk (thermodynamic-limit) critical parameters of the classical vdW model are
\begin{equation}
T_c=\frac{8a}{27b},\qquad
n_c=\frac{1}{3b},\qquad
p_c=\frac{a}{27b^2}.
\label{eq:vdW_critical}
\end{equation}

Using $\tilde T \equiv T/T_c$, $\tilde\mu\equiv \mu^{\rm eff}_0/T_c$, and the vdW critical relations \eqref{eq:vdW_critical},
the unnormalized weight \eqref{eq:weight} becomes
\begin{equation}
\begin{split}
W(N;N_{\rm max},\tilde T,\tilde\mu)
=&
\frac{(N_{\rm max}-N)^N}{N!}\\
&\times
\exp\!\left(\frac{\tilde\mu}{\tilde T}\,N
+\frac{27}{8\tilde T}\,\frac{N^2}{N_{\rm max}}\right)
\end{split}
\label{eq:w_reduced}
\end{equation}
for $N=0,1,\dots,N_{\rm max}-1$.

For a given multiplicity $N$ the reduced density is
\begin{equation}
\tilde n(N) \equiv \frac{n}{n_c}=\frac{N/V}{1/(3b)}=\frac{3N}{N_{\rm max}}\, ,
\label{eq:n_reduced}
\end{equation}
which satisfies $0\le \tilde n < 3$ due to the excluded-volume constraint $V-bN>0$.

At fixed $(N,V,T)$ the vdW pressure in the canonical description is
\begin{equation}
\label{eq:p-vdw}
p(N,V,T)=\frac{nT}{1-bn}-an^2.
\end{equation}
We call this homogeneous relation, including its metastable and unstable branches below $T_c$, the bare vdW equation of state, from which the Maxwell construction gives the equilibrium bulk isotherm.
The reduced canonical pressure \eqref{eq:p-vdw} reads
\begin{equation}
\tilde p(N;N_{\rm max},\tilde T)
=
\frac{p}{p_c}
=
8\tilde T\,\frac{N}{N_{\rm max}-N}
-27\,\frac{N^2}{N_{\rm max}^2}\, .
\label{eq:p_reduced}
\end{equation}

Because $N$ fluctuates at fixed $(T,\mu_0,V)$, quantities that depend on $N$ are averaged over the distribution~(\ref{eq:PN_def}),
\begin{equation}
\langle\ldots\rangle\equiv\sum_{N=0}^{N_{\rm max}-1}(\ldots)\,P(N)\,,
\label{eq:avg}
\end{equation}
and one generally has $\langle \tilde p\rangle \neq \tilde p(\langle \tilde n\rangle)$ at finite $V$.
The average $\langle \tilde p\rangle$ is the mechanical pressure of this ensemble, $\langle p\rangle=T\left(\partial \ln \Xi/\partial V\right)_{T,\mu_0}$, because $T\,\partial \ln Z_{\rm ce}/\partial V=p(N,V,T)$, cf.~Eqs.~(\ref{eq:Zce_vdw}) and~(\ref{eq:p-vdw}).

The resulting equation of state is illustrated in Fig.~\ref{fig:p-n}, which shows the pressure as a function of density along (a) a supercritical ($\tilde T = 1.1$) and (b) a subcritical ($\tilde T = 0.9$) isotherm for several system sizes.
On the supercritical isotherm finite-volume effects are particularly pronounced above the critical density.
At fixed temperature and mean density, the leading correction to the bulk pressure is of order $1/N_{\rm max}$.
At $\tilde T<1$ the bare vdW equation of state develops the unphysical loop, in which the pressure decreases with density and which is usually removed by the Maxwell construction.
The loop originates from the pure-phase evaluation of the partition function.
Retaining instead the globally dominant configuration of $\Xi$ at $V\to\infty$ yields the Maxwell-constructed isotherm directly~\cite{FriedliVelenik:2017}.
For a weak attraction whose range is taken to infinity after the thermodynamic limit, the Maxwell construction was derived in Refs.~\cite{Kac:1963,Lebowitz:1966}.
At finite volume the partition sum $\Xi$ contains both gas-like and liquid-like configurations, and the isotherms in Fig.~\ref{fig:p-n}(b) are monotonic in density.\footnote{This monotonicity is not a general property of the finite-volume mechanical pressure: $(\partial\langle p\rangle/\partial\mu_0)_{T,V}=\operatorname{Cov}(p,N)/T$ need not be positive, and nonmonotonic segments occur at lower temperatures, e.g.\ at $\tilde T=0.6$ and $N_{\rm max}=100$.
The integral pressure $T\ln\Xi/V$ of small-system thermodynamics~\cite{Hill:1962}, in contrast, increases monotonically with mean density at fixed temperature and volume, because its derivative with respect to $\mu_0$ is $\langle N\rangle/V$ and $(\partial\langle N\rangle/\partial\mu_0)_{T,V}=\operatorname{Var}(N)/T>0$.}
With increasing $N_{\rm max}$ the finite-volume isotherms converge to the Maxwell-constructed isotherm.
Already at $N_{\rm max}=10^3$ the pressure is nearly flat across the coexistence region.
The corresponding behavior at the same temperature in the pressure-volume plane is shown in Fig.~\ref{fig:p-v}, where $\tilde v \equiv 1/\langle\tilde n\rangle$ is the reduced volume per particle.
Because $N\le N_{\rm max}-1$, the mean reduced density is bounded above by $3(1-1/N_{\rm max})$, which at $N_{\rm max}=10$ equals $2.7$ and explains the displacement of the liquid branch toward larger $\tilde v$ in Fig.~\ref{fig:p-v}.

\begin{figure*}
\includegraphics[width=.49\textwidth]{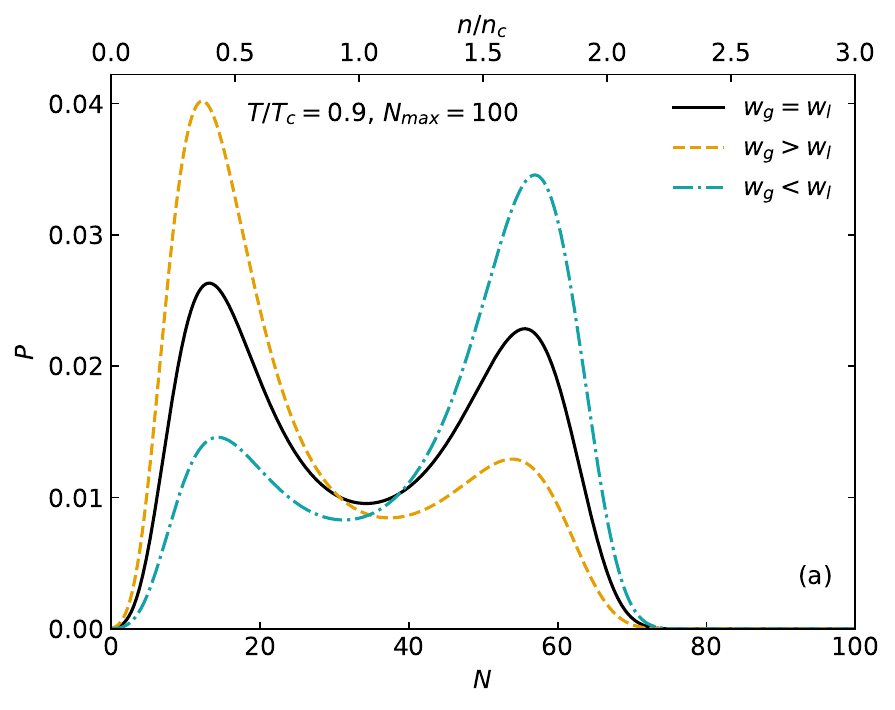}
\includegraphics[width=.49\textwidth]{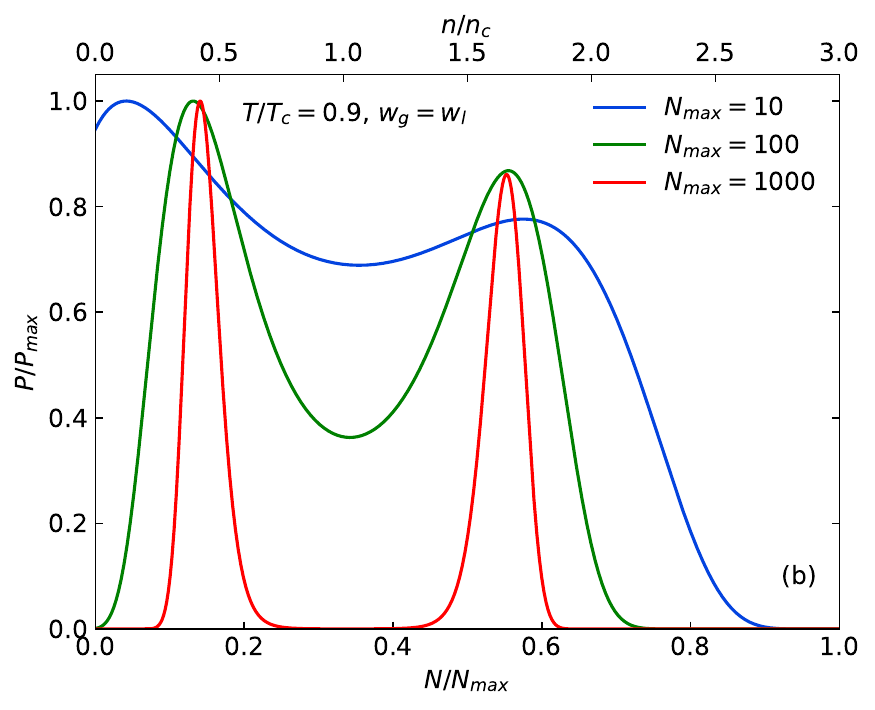}
\caption{\label{fig:PN}
Multiplicity distributions inside the coexistence region at $\tilde T \equiv T/T_c = 0.9$. The upper axis of each panel shows the corresponding reduced density $\tilde n(N) \equiv n/n_c$ of Eq.~(\ref{eq:n_reduced}).
(a) $P(N)$ at $N_{\rm max}=100$ at the equal-weights coexistence point (solid) and at nearby values of $\tilde\mu$ with $w_g>w_l$ (orange dashed) and $w_g<w_l$ (teal dash-dotted).
(b) Equal-weights coexistence distributions for $N_{\rm max}=10$, $10^2$, and $10^3$, each normalized to its maximum and shown as a function of $N/N_{\rm max}$. The curves show the continuous-$N$ envelope at its own equal-weights point (Sec.~\ref{sec:binodals}).}
\end{figure*}

\section{Finite-volume phase structure}
\label{sec:coexistence}

\subsection{Coexistence criterion and binodals}
\label{sec:binodals}

The multiplicity distribution~(\ref{eq:PN_def}) becomes bimodal over a range of chemical potentials at temperatures below, and slightly above, the bulk critical temperature $\tilde T=1$ (see Sec.~\ref{sec:spinodal}).
In the thermodynamic limit, phase coexistence is defined by equality of the grand potentials of the two phases (Maxwell construction).
To determine a proxy for the finite-volume phase coexistence line, we require that the gas-like and liquid-like states are equally probable.
Whenever $P(N)$ exhibits two local maxima at $N=N_1$ and $N=N_2$ ($N_1<N_2$), separated by a local minimum at $N=N_*$, we assign the multiplicities $N\le N_*$ to the gas-like phase and $N>N_*$ to the liquid-like phase.
The finite-volume coexistence point $\tilde\mu_{\rm coex}(\tilde T,N_{\rm max})$ is the chemical potential at which the corresponding phase weights $w_{g,l}$ satisfy the \emph{equal-weights criterion}~\cite{BorgsKotecky:1992,BorgsJanke:1992,Wilding:1995},
\begin{equation}
w_g \,\equiv \!\!\sum_{N\le N_*}\!\! P(N)\,,\quad
w_l \,\equiv \!\!\sum_{N> N_*}\!\! P(N)\,,\quad
w_g=w_l\,,
\label{eq:equal_weights}
\end{equation}
which equates the grand potentials of the two phases, $\Omega_{g,l}\equiv-T\ln(w_{g,l}\,\Xi)$.
The condition~(\ref{eq:equal_weights}) has at most one solution, because the weight ratio $w_l/w_g$ increases monotonically with the chemical potential.
The derivative at fixed $N_*$ is $d\ln(w_l/w_g)/d\tilde\mu = (N_l - N_g)/\tilde T > 0$, where $N_{g,l}$ are the conditional mean multiplicities of the two phases [cf.~Eq.~(\ref{eq:n12_coex})], and the shift of $N_*$ toward the gas-like peak with increasing $\tilde\mu$ adds further weight to the liquid-like side.
An alternative criterion is given by requiring the equality of the two peak heights, $P(N_1)=P(N_2)$~\cite{Lee:1990ti}.
This yields the same coexistence chemical potential and binodal densities in the thermodynamic limit, but leaves a residual phase-weight asymmetry set by the ratio of the two peak widths~\cite{BorgsKappler:1992}.
Its consequences for the cumulant ratios are quantified in Appendix~\ref{app:bernoulli}.

We define the conditional mean multiplicities $N_{g,l}$ of the two peaks at any $\tilde\mu$, and the finite-volume coexistence densities through their values at $\tilde\mu_{\rm coex}$,
\begin{equation}
\begin{split}
&N_{g} \equiv \frac{1}{w_g}\!\sum_{N\le N_*}\! N\,P(N)\,,
\quad
N_{l} \equiv \frac{1}{w_l}\!\sum_{N> N_*}\! N\,P(N)\,,\\
&\tilde n_{g,l}(\tilde T,N_{\rm max})
= \frac{3N_{g,l}}{N_{\rm max}}\Big|_{\tilde\mu=\tilde\mu_{\rm coex}}\,,
\end{split}
\label{eq:n12_coex}
\end{equation}
which provide the two branches of the equal-weights binodal in the $(\tilde n,\tilde T)$ plane.
We define the range of mean density between these branches to be the coexistence region.
In the thermodynamic limit $N_{\rm max}\to\infty$, $\tilde n_{g,l}(\tilde T,N_{\rm max})$ approach the bulk binodal densities $\tilde n_{g,l}(\tilde T)$.
For the equal-heights criterion we use instead the peak positions $3N_{1,2}/N_{\rm max}$, i.e.\ the most probable densities of the two phases, which approach the same limit and, unlike the conditional means, merge at the finite-volume critical point.\footnote{The finite-volume phase structure is constructed from the continuous-$N$ envelope of the weight~(\ref{eq:w_reduced}), with $N!\to\Gamma(N{+}1)$ and the sums in Eqs.~(\ref{eq:equal_weights}) and~(\ref{eq:n12_coex}) replaced by the corresponding integrals.
For the envelope the coexistence and bimodality boundaries are sharp, whereas for the physical, integer-valued distribution they are blurred by discreteness at small $N_{\rm max}$.}

Figure~\ref{fig:PN}(a) shows how the weight shifts from the gas-like to the liquid-like peak as $\tilde\mu$ increases through $\tilde\mu_{\rm coex}$.
At the coexistence point the two-peak structure sharpens with increasing system size [Fig.~\ref{fig:PN}(b)], because the separation of the peaks, $\Delta N\equiv N_l-N_g$, grows as $N_{\rm max}$ while their widths grow only as $\sqrt{N_{\rm max}}$.
At $N_{\rm max}=10$ the gas-like peak is pushed toward the $N=0$ boundary by few-particle effects, see Sec.~\ref{sec:phase_diagram}.

\subsection{Spinodal and critical point}
\label{sec:spinodal}

The coexistence criteria of Sec.~\ref{sec:binodals} apply where $P(N)$ is bimodal.
At fixed $\tilde T$, this is the case within a window of $\tilde\mu$, which exists only below a size-dependent temperature.
In the thermodynamic limit, the edges of this window correspond to the spinodal, where metastability ends, and this temperature to the critical point.
Their finite-volume counterparts follow from the curvature of $\ln W$.

For any weight of the form~(\ref{eq:weight}), treated as a function of continuous $N$, the chemical potential enters $\ln W$ only through a term linear in $N$.
It therefore drops out of the curvature, $d^2\ln W/dN^2=-F''(N)/T$, where $F(N)=-T\ln Z_{\rm ce}(V,T,N)$ is the canonical free energy of the subsystem.
A bimodal $P(N)$ is possible at some value of the chemical potential if and only if $F(N)$ is nonconvex, i.e.\ $F''(N)<0$ for some $N$.
As the chemical potential approaches an edge of the bimodal window, one peak of $P(N)$ merges with the valley, and both disappear at an inflection point of $F(N)$, unless the peak lies at the boundary $N=0$ (Sec.~\ref{sec:phase_diagram}).
The finite-volume spinodal, the locus of the densities $N/V$ at which an interior peak disappears, is therefore
\begin{equation}
F''(N;V,T)=0\,,
\label{eq:spinodal_general}
\end{equation}
and the finite-volume critical point, where two inflection points of $F(N)$ merge, is given by
\begin{equation}
F''(N;V,T)=F'''(N;V,T)=0\,.
\label{eq:cp_general}
\end{equation}

In mean-field models the subsystem is homogeneous at each $N$, and at fixed density $n=N/V$ its free energy has the large-volume expansion
\begin{equation}
F(N;V,T)=Vf(n,T)+f_1(n,T)+\mathcal O(1/V)\,,
\label{eq:F_expansion}
\end{equation}
where $f$ is the bare free-energy density of the homogeneous system, before the Maxwell construction, and $f_1$ is the leading finite-size correction, defined up to terms independent of $n$.
Since $f''(n)=n^{-1}(\partial p/\partial n)_T$, the spinodal condition~(\ref{eq:spinodal_general}) becomes
\begin{equation}
\left(\frac{\partial p}{\partial n}\right)_{\!T}\simeq-\frac{n\,f_1''(n)}{V}\,,
\label{eq:spinodal_mf}
\end{equation}
where $p$ is the bare pressure at $n=N/V$.
As $V\to\infty$ at fixed $n$, the right-hand side vanishes and the bare spinodal and bulk critical point are recovered.\footnote{The finite-volume spinodal derived here is distinct from the droplet evaporation/condensation transition of finite \emph{closed} systems~\cite{Binder:2003,MacDowell:2004,NeuhausHager:2003}, which is set by the interface free energy of a critical droplet.}
The critical temperature shifts by
\begin{equation}
T_c(V)-T_c\simeq-\frac{n_c\,f_1''(n_c)}{V\,(\partial^2p/\partial T\,\partial n)_c}\,,
\label{eq:Tc_shift_mf}
\end{equation}
with the derivatives taken at the bulk critical point, while the density shift depends on higher derivatives of $p$ and $f_1$.
The correction $f_1$ is not fixed by the bulk equation of state.
For classical particles it contains the term $(T/2)\ln n$ from the Stirling expansion of $N!$, which contributes $T/(2N)$ to the right-hand side of Eq.~(\ref{eq:spinodal_mf}).
Taken alone, this term places the finite-volume spinodal outside the bare one and raises the critical temperature.

\begin{figure*}
\includegraphics[width=.49\textwidth]{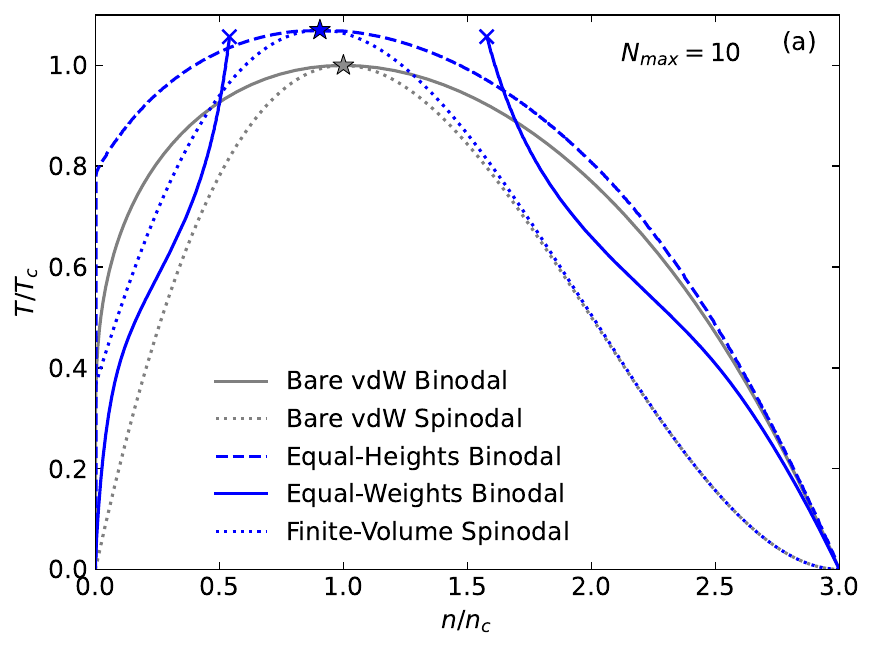}
\includegraphics[width=.49\textwidth]{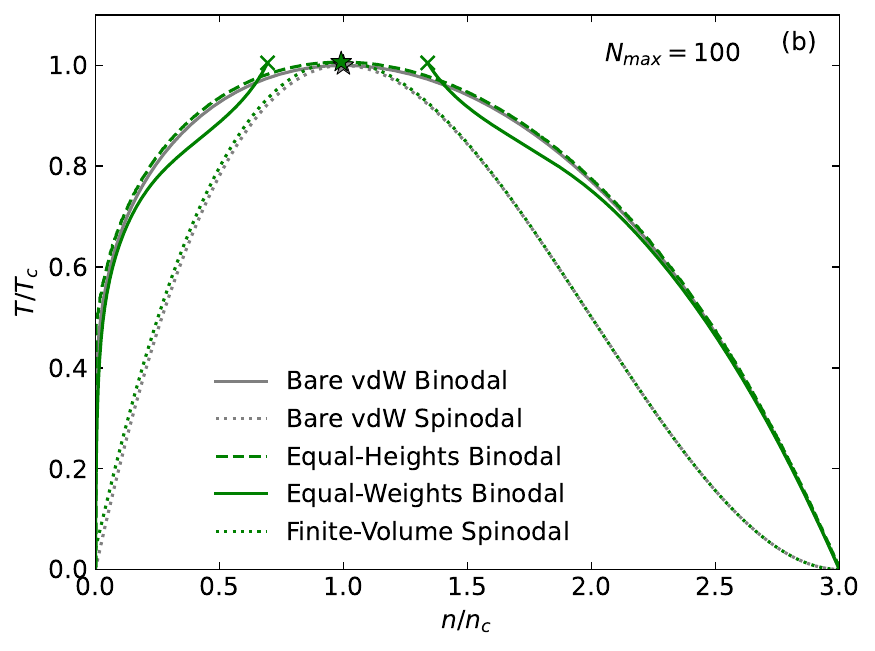}
\caption{\label{fig:binodals}
Finite-volume phase structure in the $(\tilde n, \tilde T)$ plane for (a) $N_{\rm max}=10$ and (b) $N_{\rm max}=100$: equal-weights binodals of Eqs.~(\ref{eq:equal_weights}) and~(\ref{eq:n12_coex}) (solid), equal-heights binodals given by the peak positions (dashed), and finite-volume spinodals of Eq.~(\ref{eq:spinodal}) (dotted), together with the bulk vdW binodal (gray solid) and spinodal (gray dotted).
Colored stars mark the finite-volume critical points of Eq.~(\ref{eq:cp_general}), and the gray star marks the bulk vdW critical point.
Crosses mark the endpoints of the equal-weights binodals, slightly below the finite-volume critical points, whereas the equal-heights binodals close at those critical points.
}
\end{figure*}

For the vdW model, in the reduced variables of Eq.~(\ref{eq:w_reduced}), the curvature of the free energy is
\begin{equation}
\begin{split}
\frac{F''(N)}{T}
&=\mathcal S(N;N_{\rm max})-\frac{27}{4\tilde TN_{\rm max}}\,,\\
\mathcal S(N;N_{\rm max})&\equiv\psi'(N{+}1)+\frac{1}{N_{\rm max}-N}\\
&\quad+\frac{N_{\rm max}}{(N_{\rm max}-N)^2}\,.
\end{split}
\label{eq:lnw_curvature}
\end{equation}
The part $\mathcal S$ without the attraction does not depend on $\tilde T$, so the spinodal condition~(\ref{eq:spinodal_general}) gives the finite-volume spinodal in closed form,
\begin{equation}
\tilde T_{\rm sp}(\tilde n;N_{\rm max})=\frac{27}{4N_{\rm max}\,\mathcal S(\tilde nN_{\rm max}/3;N_{\rm max})}\,.
\label{eq:spinodal}
\end{equation}

At fixed reduced density $\tilde n$, expanding $\mathcal S$ in powers of $1/N_{\rm max}$, with $N=\tilde nN_{\rm max}/3$ and $\psi'(N{+}1)=1/N-1/(2N^2)+\mathcal O(N^{-3})$, gives
\begin{equation}
\tilde T_{\rm sp}(\tilde n;N_{\rm max})
=\frac{\tilde n(3-\tilde n)^2}{4}\left[1+\frac{(3-\tilde n)^2}{6\tilde nN_{\rm max}}\right]+\mathcal O(N_{\rm max}^{-2})\,,
\label{eq:spinodal_asympt}
\end{equation}
whose leading term is the bare vdW spinodal, $(\partial\tilde p/\partial\tilde n)_{\tilde T}=0$, and whose $1/N_{\rm max}$ correction is the Stirling contribution $T/(2N)$ to Eq.~(\ref{eq:spinodal_mf}), since Eq.~(\ref{eq:Zce_vdw}) gives $f_1=(T/2)\ln n$.
At finite $N_{\rm max}$ the spinodal is shifted to higher temperatures, most strongly on the dilute side [Fig.~\ref{fig:binodals}(a)].

For the vdW model, the finite-volume critical point~(\ref{eq:cp_general}), where $\partial\mathcal S/\partial N=0$ at $N=N_c$, is the maximum $\tilde T_c(N_{\rm max})$ of the spinodal~(\ref{eq:spinodal}), reached at $\tilde n_c(N_{\rm max})=3N_c/N_{\rm max}$.
The maximum of Eq.~(\ref{eq:spinodal_asympt}), which at leading order lies at $\tilde n=1$, yields the finite-size shifts
\begin{equation}
\tilde T_c(N_{\rm max})=1+\frac{2}{3N_{\rm max}}\,,
\qquad
\tilde n_c(N_{\rm max})=1-\frac{8}{9N_{\rm max}}\,,
\label{eq:Tc_asympt}
\end{equation}
valid up to corrections of order $N_{\rm max}^{-2}$.\footnote{The coefficients in Eq.~(\ref{eq:Tc_asympt}) depend not only on the vdW equation of state but also on the form of the canonical partition function~(\ref{eq:Zce_vdw}) at finite $N$.
For example, replacing $V-bN$ by $V-b(N-1)$ in Eq.~(\ref{eq:Zce_vdw}) leaves the equation of state unchanged in the thermodynamic limit, but raises the temperature shift from $2/(3N_{\rm max})$ to $5/(3N_{\rm max})$.}
The temperature shift is Eq.~(\ref{eq:Tc_shift_mf}) with $f_1''(n_c)=-T_c/(2n_c^2)$, $(\partial^2p/\partial T\,\partial n)_c=(1-bn_c)^{-2}=9/4$, and $n_cV=N_{\rm max}/3$.
Already at $N_{\rm max}=10$ these forms reproduce the position of the exact maximum of Eq.~(\ref{eq:spinodal}) within $1\%$.

\begin{figure*}
\includegraphics[width=.48\textwidth]{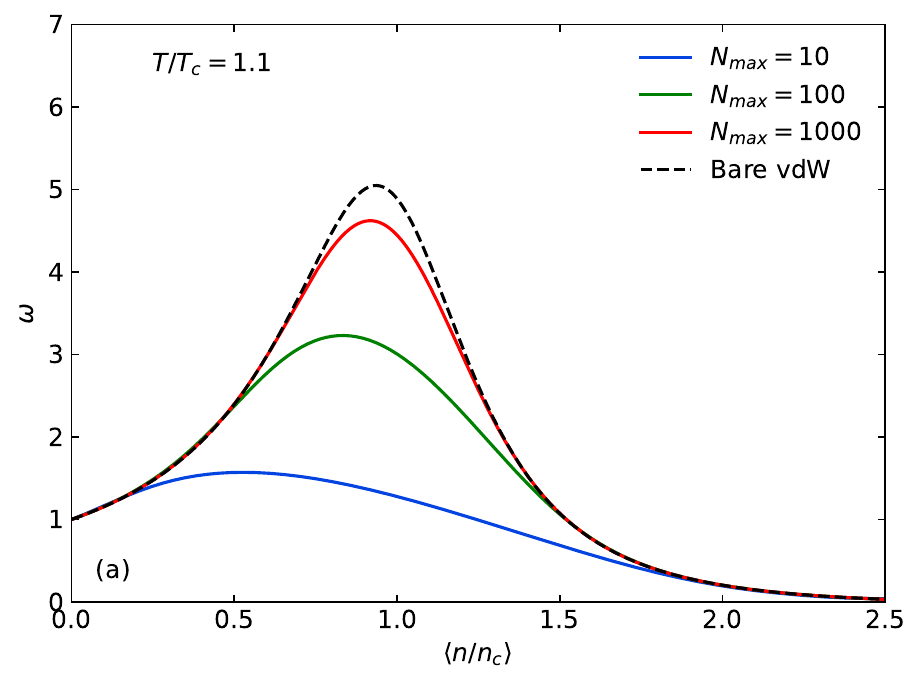}
\includegraphics[width=.50\textwidth]{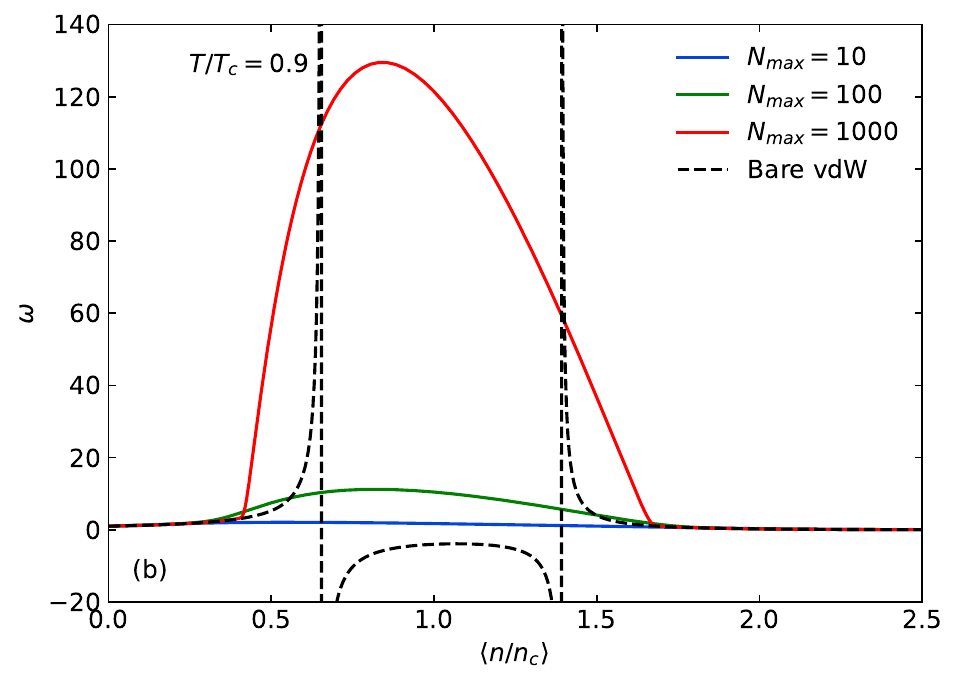}
\caption{\label{fig:omega}
Scaled variance of the particle number distribution as a function of mean reduced density in (a) the supercritical region ($\tilde T \equiv T/T_c = 1.1$) and in (b) the subcritical region ($\tilde T = 0.9$), for $N_{\rm max}=10$, $10^2$, and $10^3$.
The dashed curves show the bare vdW result.
In (b) this is the pure-phase equation of state continued through the coexistence region, with $\omega$ diverging at the spinodals and negative between them.
}
\end{figure*}

\subsection{Finite-volume phase diagram}
\label{sec:phase_diagram}

Figure~\ref{fig:binodals} combines the results of Secs.~\ref{sec:binodals} and~\ref{sec:spinodal} for (a) $N_{\rm max} = 10$ and (b) $N_{\rm max} = 100$.
The finite-volume binodals converge to the bulk binodals as the system grows.
At finite size the top of the coexistence region lies above the bulk critical point.

The equal-weights binodals of Sec.~\ref{sec:binodals} terminate slightly below the finite-volume critical point.
Near the endpoint the valley of $P(N)$ is shallow, and splitting $P(N)$ at the valley as in Eq.~(\ref{eq:equal_weights}) leaves more than half of the weight on the liquid-like side throughout the interval of $\tilde\mu$ in which $P(N)$ is bimodal, so that the criterion has no solution.
The equal-heights binodal closes at the critical point, where the two maxima of $P(N)$ merge, whereas the conditional means remain separated by a distance of the order of the peak width.

Most of the difference between the two binodals in Fig.~\ref{fig:binodals}(a) comes from using conditional mean densities for the equal-weights binodal and peak positions for the equal-heights binodal: with the same density definition, the two criteria differ by less than $0.1$ in $\tilde n$ at $N_{\rm max}=10$ and by less than $0.02$ at $N_{\rm max}=100$.

At $N_{\rm max}=10$ the gas-like phase holds fewer than two particles on average, and few-particle effects shape the gas branches in Fig.~\ref{fig:binodals}(a).
The gas branch of the finite-volume spinodal meets the $\tilde n=0$ axis at $\tilde T\approx 0.37$, below which the gas-like peak disappears at the boundary $N=0$ rather than at an inflection point.
The gas-like maximum at the equal-heights point lies at the $N=0$ boundary up to $\tilde T\approx0.8$, so the gas branch of the equal-heights binodal runs along the $\tilde n=0$ axis.
The gas density on the equal-weights branch remains positive even when the gas peak is at $N=0$, because states with $N>0$ contribute to the conditional mean $N_g$.
Over most of its length this branch lies inside the finite-volume spinodal, which bounds the peak positions but not the conditional means.

\section{Particle number fluctuations}
\label{sec:fluctuations}
At fixed $(\tilde T,\tilde\mu,N_{\rm max})$ we evaluate particle number cumulants $\kappa_n$ from the multiplicity distribution $P(N)$, defined as
\begin{equation}
\kappa_n \;=\; \left.\frac{d^n}{dt^n}\,\ln\!\left\langle e^{tN}\right\rangle\right|_{t=0}\,.
\end{equation}
The commonly used measures are the scaled variance and the normalized skewness and kurtosis,
\begin{equation}
\omega \equiv \frac{\kappa_2}{\kappa_1}\,,\qquad
S\sigma \equiv \frac{\kappa_3}{\kappa_2}\,,\qquad
\kappa\sigma^2 \equiv \frac{\kappa_4}{\kappa_2}\,,
\label{eq:omega_def}
\end{equation}
which behave as intensive quantities in pure phases outside the coexistence region.
Here $\sigma^2\equiv\kappa_2$.
Inside the coexistence region, the scaling is different, and the intensive behavior holds for the standardized ratios $\kappa_n/\kappa_2^{n/2}$ with $n\ge 3$ (in particular the standardized skewness $S\equiv\kappa_3/\kappa_2^{3/2}$ and the standardized kurtosis $\kappa\equiv\kappa_4/\kappa_2^2$), for which we derive universal limits.

\subsection{Cumulant ratios across the phase diagram}
\label{sec:maps}

Figure~\ref{fig:omega} shows the scaled variance along (a) a supercritical and (b) a subcritical isotherm.
At $\tilde T = 1.1$ the bulk scaled variance exhibits a finite peak near the critical density.
At finite $N_{\rm max}$ this peak is suppressed and broadened, and the finite-volume results approach the bulk curve as the system grows.
At the bulk critical point, $\tilde T = \langle\tilde n\rangle = 1$, the bulk scaled variance diverges, and at finite volume it grows as $\omega \propto \sqrt{V}$~\cite{Poberezhnyuk:2020ayn}, see Sec.~\ref{sec:cp}.

At $\tilde T = 0.9$, phase-composition fluctuations enhance the scaled variance inside the coexistence region.
For well-separated peaks, unless one phase is rare, $\kappa_2$ is dominated by the inter-peak term $w_g w_l (\Delta N)^2$ of Eq.~(\ref{eq:kappa2_explicit}).
Since $\Delta N \propto N_{\rm max}$ and $\kappa_1 \propto N_{\rm max}$, the scaled variance grows as $\omega \propto N_{\rm max} \propto V$, i.e., it behaves as an \emph{extensive} quantity inside the coexistence region.
At equal weights, $\omega \simeq N_{\rm max}\,(\tilde n_l-\tilde n_g)^2/[6\,(\tilde n_g+\tilde n_l)]$.
Unlike the bare vdW curve, the finite-volume curves show no divergence at the bare spinodals.
The equilibrium enhancement of $\omega$ is therefore distinct from the enhancement of fluctuations by spinodal instabilities, which arises when matter is driven through a first-order transition out of equilibrium~\cite{Sasaki:2007db,Steinheimer:2012gc,Steinheimer:2016bet}.

\begin{figure*}
\includegraphics[width=\textwidth]{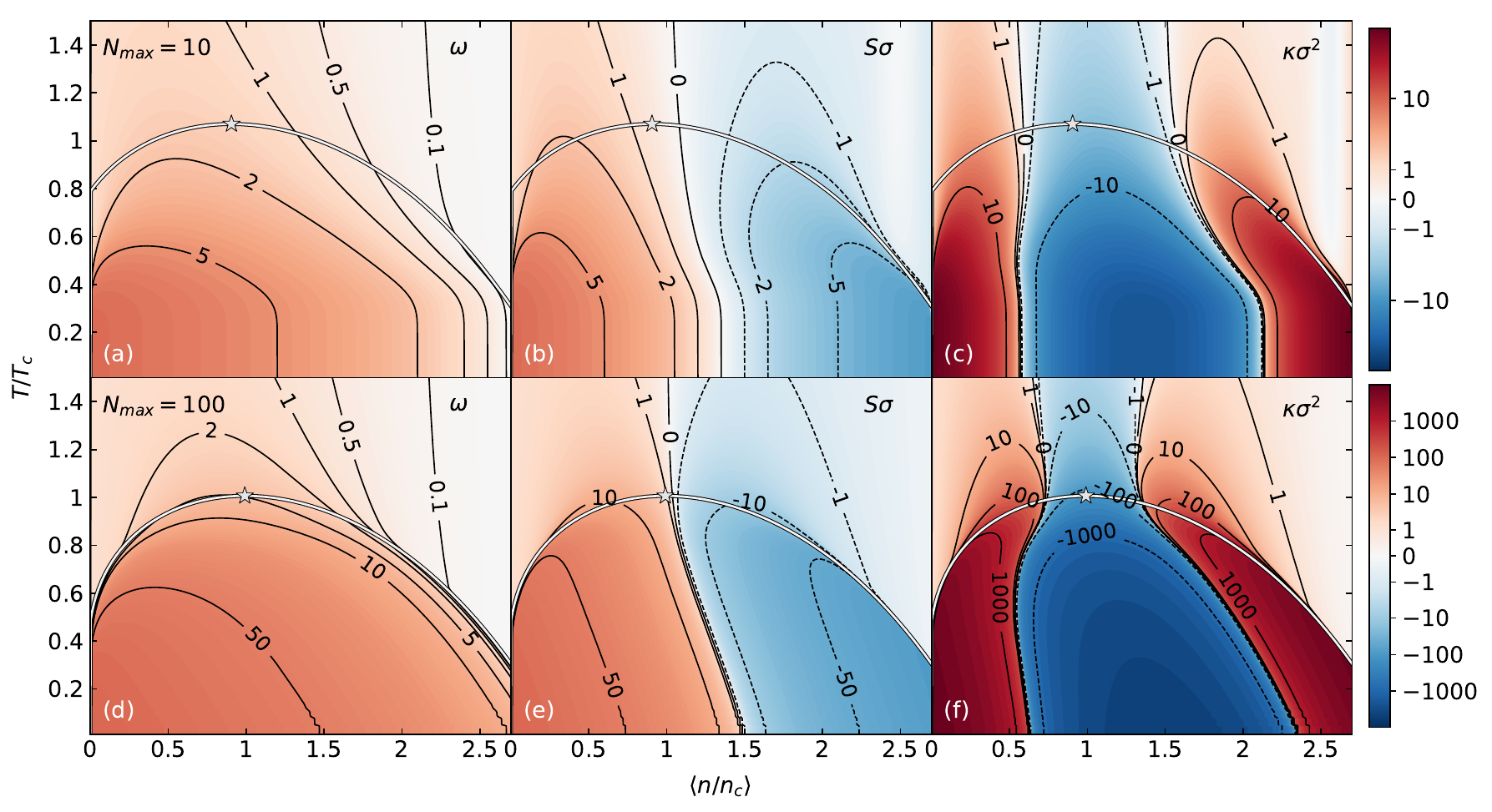}
\caption{\label{fig:maps}
Scaled variance $\omega$, normalized skewness $S\sigma$, and normalized kurtosis $\kappa\sigma^2$ of Eq.~(\ref{eq:omega_def}) as functions of mean reduced density and temperature at $N_{\rm max}=10$ [(a)--(c)] and $N_{\rm max}=100$ [(d)--(f)].
The three panels in each row share the color scale shown at right.
The white curve is the equal-heights binodal of Sec.~\ref{sec:binodals}, and the star marks the finite-volume critical point of Eq.~(\ref{eq:cp_general}).
Dashed contours mark negative levels.
The density range ends at $\langle\tilde n\rangle = 2.7$.
Closer to the packing limit the ratios are dominated by the integer-$N$ discreteness, cf.\ Sec.~\ref{sec:universal}.
}
\end{figure*}

Figure~\ref{fig:maps} shows the cumulant ratios across the density--temperature plane for two system sizes, $N_{\rm max} = 10$~(top) and $N_{\rm max} = 100$~(bottom).
Above the critical temperature the cumulant ratios retain the qualitative structure found in bulk matter~\cite{Vovchenko:2015uda}, with the skewness changing from positive to negative near the critical density and the kurtosis negative around it.
Inside the coexistence region, the sign patterns for well-separated peaks follow the inter-peak terms of Eqs.~(\ref{eq:kappa3_explicit}) and~(\ref{eq:kappa4_explicit}).
The leading inter-peak contributions give $S\sigma\simeq(w_g-w_l)\,\Delta N$, so the skewness changes sign near the equal-weights locus, and $\kappa\sigma^2\simeq(1-6w_gw_l)(\Delta N)^2$, producing a deep negative valley where the two phases have comparable weights and positive values near the binodals, where one phase is rare.
Since $\Delta N\propto V$, these magnitudes grow with the system size at fixed phase weights, as does $\omega$, whereas outside the coexistence region the ratios approach their bulk values.

\subsection{Universal ratios in the coexistence region}
\label{sec:universal}

Wherever $P(N)$ is bimodal, its cumulants admit an exact
decomposition into intra-peak contributions and inter-peak terms governed by the phase weights, derived at all orders in Appendix~\ref{app:bernoulli}.
We consider increasing volumes at fixed subcritical temperature with both phase weights remaining nonvanishing as $V\to\infty$.
In the present ensemble, where $d\ln(w_l/w_g)/d\tilde\mu\propto N_{\rm max}$ (Sec.~\ref{sec:binodals}), this confines $\tilde\mu$ to a window of width $\propto 1/N_{\rm max}$ around $\tilde\mu_{\rm coex}$, although the corresponding mean density spans the coexistence region.
Because $(\Delta N)^n\propto N_{\rm max}^n$ and the intra-peak cumulants grow only linearly with $N_{\rm max}$ [cf.~Fig.~\ref{fig:PN}(b)], the leading inter-peak term gives
\begin{equation}
\kappa_n \;=\; (\Delta N)^n\,\xi_n^B(w_l) \;+\; \mathcal{O}\bigl(N_{\rm max}^{\,n-1}\bigr)\,,
\qquad n\ge 2\,,
\label{eq:leading_asymptotic}
\end{equation}
where $\xi_n^B(w_l)$ are the cumulants of a Bernoulli random variable equal to $1$ in the liquid-like phase and $0$ in the gas-like phase, with probabilities $w_l$ and $w_g=1-w_l$.
In particular, the Bernoulli cumulants read
\begin{equation}
\begin{split}
&\xi_2^B = w_g w_l\,, \qquad \xi_3^B = w_g w_l\,(w_g-w_l)\,,\\
&\xi_4^B = w_g w_l\,(1-6 w_g w_l)\,.
\end{split}
\label{eq:xi_low}
\end{equation}
The standardized cumulant ratios therefore approach limits that depend only on the phase weights and not on the equation of state,
\begin{equation}
\frac{\kappa_n}{\kappa_2^{n/2}}\;\xrightarrow{N_{\rm max}\to\infty}\;\frac{\xi_n^B(w_l)}{[\xi_2^B(w_l)]^{n/2}}\,.
\label{eq:universal_ratio}
\end{equation}

\begin{figure*}
\includegraphics[width=.49\textwidth]{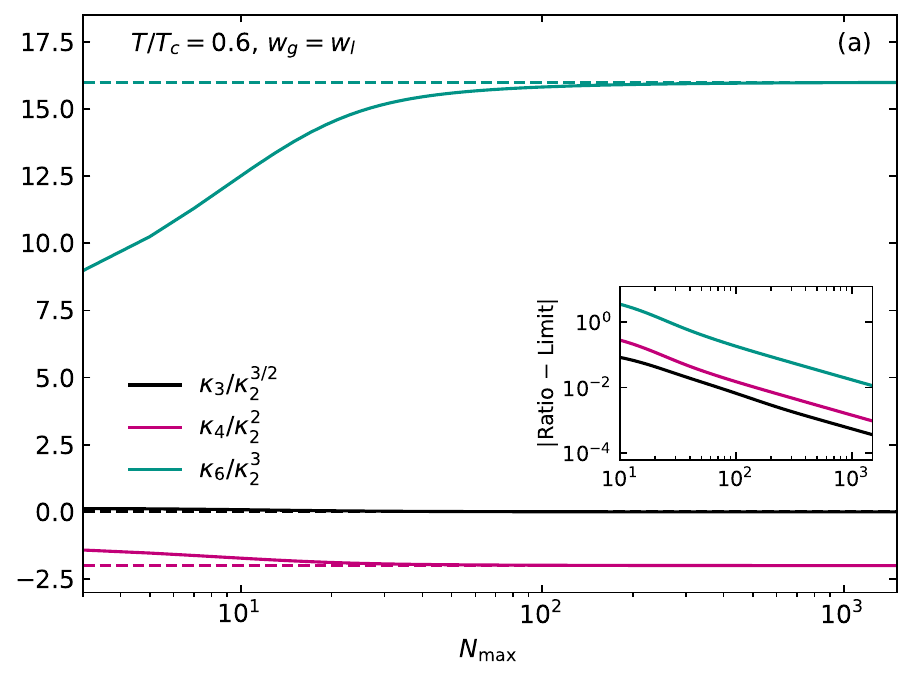}
\includegraphics[width=.49\textwidth]{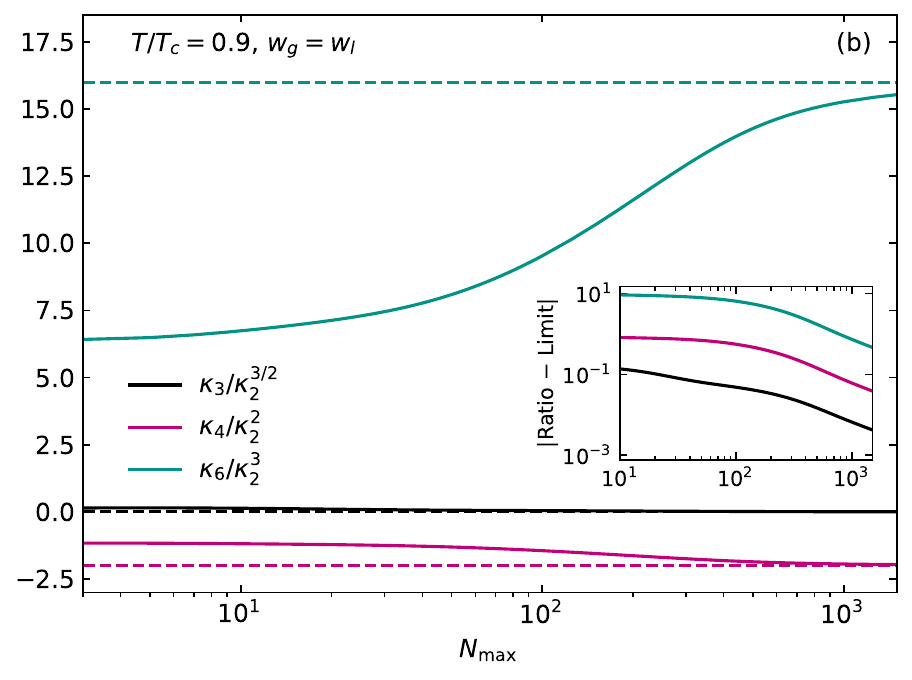}
\caption{\label{fig:convergence}
Standardized cumulant ratios $\kappa_3/\kappa_2^{3/2}$ (black), $\kappa_4/\kappa_2^2$ (magenta), and $\kappa_6/\kappa_2^3$ (teal) of the continuous-$N$ envelope at its equal-weights point (Sec.~\ref{sec:binodals}), as functions of $N_{\rm max}$ at (a) $\tilde T \equiv  T/T_c = 0.6$ and (b) $\tilde T = 0.9$.
The dashed lines show the limiting values $0$, $-2$, and $16$ of Eq.~(\ref{eq:kappa4_universal}).
Inset: absolute deviations from the limiting values versus $N_{\rm max}$ on a log-log scale.
 }
\end{figure*}

On the finite-volume coexistence locus defined by the equal-weights criterion, Eq.~(\ref{eq:equal_weights}), $w_g = w_l = 1/2$ and the Bernoulli variable is symmetric.
The odd-order ratios $\kappa_{2k+1}/\kappa_2^{(2k+1)/2}$ with $k\ge 1$ therefore vanish in the large-volume limit, and Eq.~(\ref{eq:universal_ratio}) yields the two-state limits\footnote{The universal hierarchy starts at third order because Eq.~(\ref{eq:universal_ratio}) is trivial for $n=2$ and the ratios involving $\kappa_1$, the only cumulant sensitive to the absolute position of the peaks, are not universal: at equal weights $\kappa_1 = (N_g+N_l)/2$ and $\kappa_2 \to (\Delta N)^2/4$, hence $\kappa_1/\kappa_2^{1/2} \to (\tilde n_g+\tilde n_l)/(\tilde n_l-\tilde n_g)$, which is set by the bulk binodal densities $\tilde n_{g,l}(\tilde T)$ and hence by the temperature and the equation of state.}
\begin{equation}
\frac{\kappa_3}{\kappa_2^{3/2}}\to 0\,,\qquad
\frac{\kappa_4}{\kappa_2^{2}}\to -2\,,\qquad
\frac{\kappa_6}{\kappa_2^{3}}\to 16\,.
\label{eq:kappa4_universal}
\end{equation}
The value $-2$, i.e.\ $B_4 \to 1$ for the Binder cumulant $B_4 = 3 + \kappa_4 / \kappa_2^2$, is the two-state value used as a finite-size diagnostic of first-order transitions~\cite{Binder:1984llk,Ejiri:2007ga}, and it was obtained on the coexistence line for the distribution of the order parameter near the QCD critical point~\cite{Stephanov:2011pb} and for the net-baryon number at finite volume~\cite{Kovacs:2025gct}.
Along an isotherm inside the coexistence region, Eq.~(\ref{eq:universal_ratio}) gives $\kappa_4/\kappa_2^2 \to 1/(w_g w_l) - 6$, which attains its minimum $-2$ exactly at $w_g = w_l = 1/2$.
To leading order in $1/N_{\rm max}$, the equal-weights locus coincides with the minimum of $\kappa_4/\kappa_2^2$ along the isotherm.
A similar extremum of the standardized fourth-order cumulant is used to locate first-order transitions in finite-size scaling~\cite{Binder:1984llk,Challa:1986}.

Figure~\ref{fig:convergence} shows the approach to the limits~(\ref{eq:kappa4_universal}) at the equal-weights point with increasing $N_{\rm max}$, at (a) $\tilde T = 0.6$ and (b) $\tilde T = 0.9$.
The deviations decrease asymptotically as $1/N_{\rm max}$ (insets).\footnote{Figure~\ref{fig:convergence} uses the continuous-$N$ envelope, because the integer position of the valley would make the skewness at the equal-weights point jump at small $N_{\rm max}$.
For $N_{\rm max}\ge 50$ the integer-valued distribution at its equal-weights point, where this point exists, gives the ratios of Fig.~\ref{fig:convergence} within $0.05$.}
The approach is slow at $\tilde T = 0.9$, where $\kappa_4/\kappa_2^2$ equals $-1.44$ at $N_{\rm max} = 10^2$ and $-1.94$ at $N_{\rm max} = 10^3$.
The convergence is faster deeper inside the coexistence region [Fig.~\ref{fig:convergence}(a)] and slower toward the critical point, as quantified in Sec.~\ref{sec:cp}.
At system sizes $N_{\rm max} \sim 10$--$10^2$ the limiting values indicate the sign and magnitude of the effect but do not provide quantitative predictions.
With the nucleon excluded-volume parameter $b \approx 3.4~{\rm fm}^3$ of the vdW description of nuclear matter~\cite{Vovchenko:2015vxa}, these sizes correspond to $V = b N_{\rm max} \approx 34$--$340~{\rm fm}^3$.

Away from the equal-weights locus, the individual standardized ratios depend on the phase weights.
The Bernoulli cumulants~(\ref{eq:xi_low}) nevertheless obey the identity $\xi_4^B\xi_2^B-(\xi_3^B)^2=-2\,(w_gw_l)^3$, so that the limit
\begin{equation}
\Lambda \equiv \frac{\kappa_4}{\kappa_2^{2}} - \left(\frac{\kappa_3}{\kappa_2^{3/2}}\right)^{\!2}
= \frac{\kappa_4\kappa_2-\kappa_3^2}{\kappa_2^3}
\;\xrightarrow{N_{\rm max}\to\infty}\; -2
\label{eq:invariant}
\end{equation}
holds on any locus that keeps both phases at nonvanishing probability, independently of the coexistence criterion and of the position inside the coexistence region.
The combination $\Lambda$ eliminates the phase weight, the single parameter of the limits~(\ref{eq:universal_ratio}), and extends the two-state value $\kappa_4/\kappa_2^2 \to -2$ from equal weights to arbitrary weights.
Since the limits~(\ref{eq:universal_ratio}) depend on $w_l$ alone, one weight-independent relation of this kind follows at each higher order.
For instance, at sixth order one has $\kappa_6/\kappa_2^{3} - (\kappa_3/\kappa_2^{3/2})^4 + 22\,(\kappa_3/\kappa_2^{3/2})^2 \to 16$.

\begin{figure*}
\includegraphics[width=\textwidth]{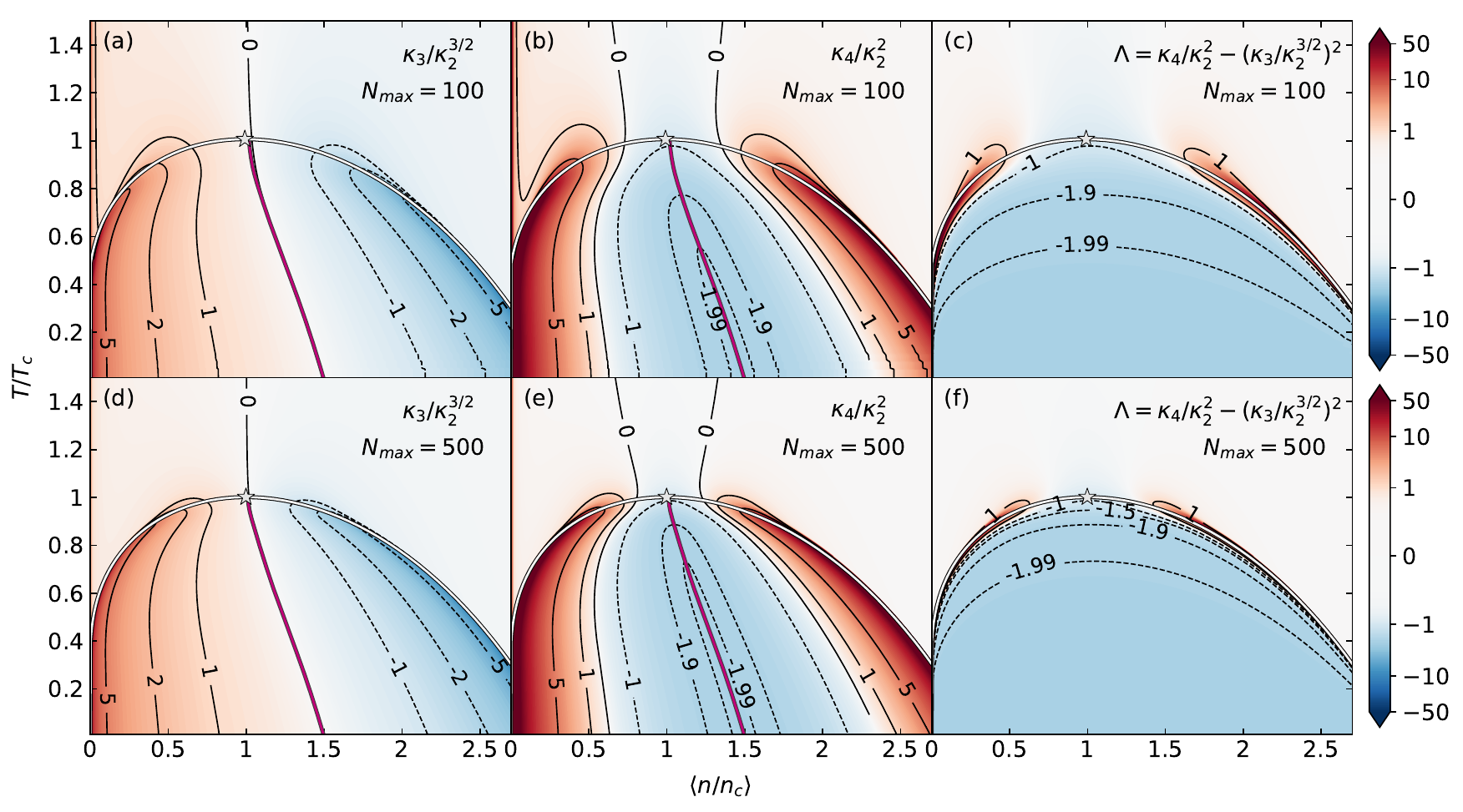}
\caption{\label{fig:maps2}
Cumulant ratios $\kappa_3/\kappa_2^{3/2}$ and $\kappa_4/\kappa_2^{2}$ and the combination $\Lambda$ of Eq.~(\ref{eq:invariant}) as functions of mean reduced density and temperature at $N_{\rm max}=100$ [(a)--(c)] and $N_{\rm max}=500$ [(d)--(f)].
The three panels in each row share the color scale shown at right.
The magenta curve in (a), (b), (d), and (e) marks the equal-weights coexistence locus of Eq.~(\ref{eq:equal_weights}), where $\langle\tilde n\rangle = [\tilde n_g(\tilde T,N_{\rm max})+\tilde n_l(\tilde T,N_{\rm max})]/2$.
The white curve and the star are as in Fig.~\ref{fig:maps}, and dashed contours mark negative levels.
The density range is as in Fig.~\ref{fig:maps}.
}
\end{figure*}

The value $-2$ is a lower bound for an arbitrary distribution, as given by the Pearson inequality~\cite{Pearson:1916,Wilkins:1944}.
It holds because $(\Lambda+2)\,\kappa_2^3$ is the determinant of the covariance matrix of $\delta N \equiv N - \langle N\rangle$ and $(\delta N)^2$.
This determinant is nonnegative and vanishes exactly when the distribution is supported on two points~\cite{Wilkins:1944}.
For real-valued unimodal distributions the bound tightens to $\Lambda \geq -186/125 \approx -1.49$~\cite{Klaassen:2000}.
For integer-valued distributions this bound holds up to corrections due to discreteness, which become negligible when the width of $P(N)$ is large compared with the unit spacing of $N$.
Values $\Lambda < -1.49$ thus exclude a unimodal multiplicity distribution, and values $\Lambda \approx -2$ indicate a distribution concentrated near two values.

Figure~\ref{fig:maps2} shows the standardized ratios and their combination $\Lambda$ across the $(\langle\tilde n\rangle,\tilde T)$ plane at $N_{\rm max}=100$ and $500$ in the vdW model.
Inside the coexistence region the skewness changes sign and $\kappa_4/\kappa_2^2$ is closest to $-2$ near the equal-weights locus, whereas $\Lambda$ has only a shallow minimum there.
The combination $\Lambda$ approaches $-2$ in the central part of the coexistence region and deviates from it toward the critical point and the binodals.
With increasing system size, the region where $\Lambda \approx -2$ fills up the whole coexistence region.

\begin{figure*}
\includegraphics[width=.49\textwidth]{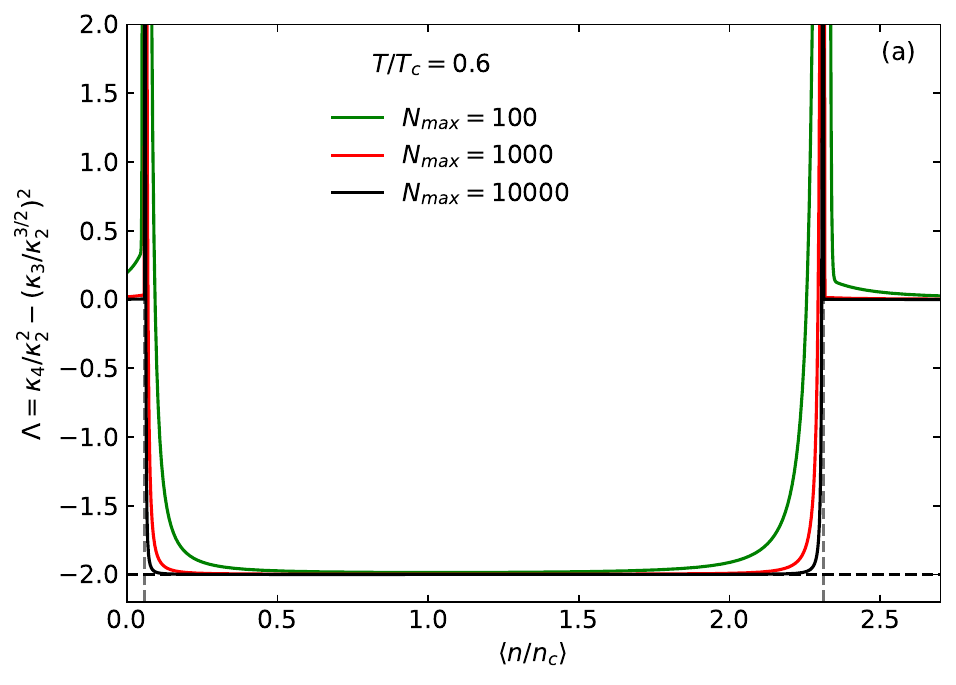}
\includegraphics[width=.49\textwidth]{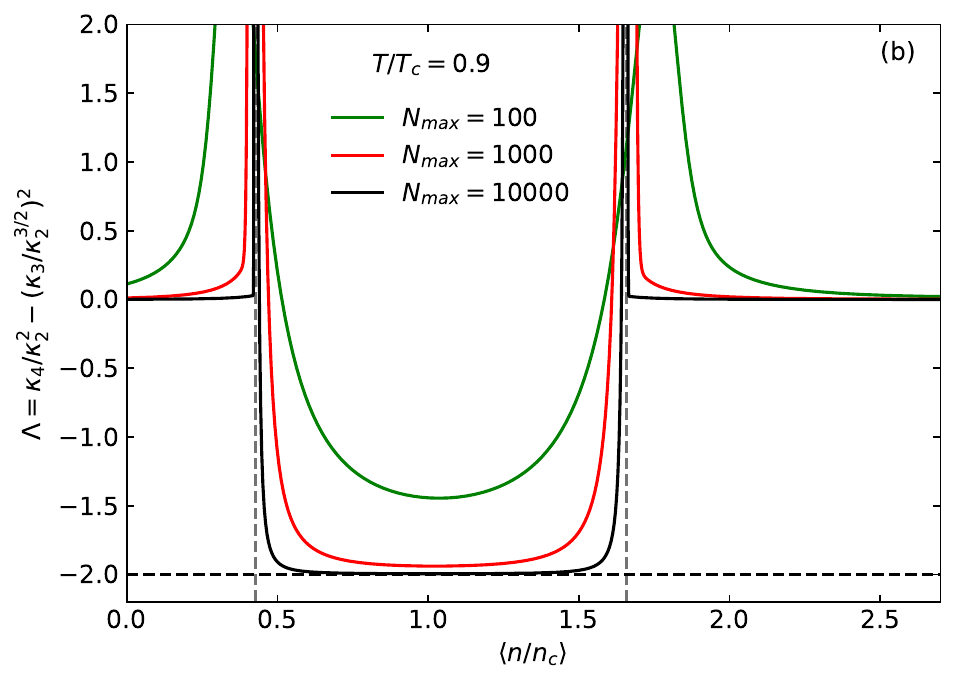}
\caption{\label{fig:invariant}
The combination $\Lambda$ of Eq.~(\ref{eq:invariant}) as a function of the mean reduced density along the (a) $\tilde T \equiv T/T_c = 0.6$ and (b) $\tilde T = 0.9$ isotherms for $N_{\rm max}=10^2$, $10^3$, and $10^4$.
Inside the coexistence region $\Lambda$ forms a plateau that approaches the two-state value $-2$ with increasing system size.
The vertical dashed lines mark the bulk vdW binodal densities, and the horizontal dashed line the two-state value $-2$.
}
\end{figure*}

The approach to the limit~(\ref{eq:invariant}) at arbitrary weights follows from Eqs.~(\ref{eq:kappa2_explicit})--(\ref{eq:kappa4_explicit}), which express the cumulants through the intra-peak cumulants $\kappa_{n,g}$ and $\kappa_{n,l}$ of the two phases.
To first order in $\kappa_{2,g}/(\Delta N)^2$ and $\kappa_{2,l}/(\Delta N)^2$, the terms in $\Delta\kappa_2\equiv\kappa_{2,l}-\kappa_{2,g}$ cancel, the intra-peak cumulants of third and fourth order do not contribute, and
\begin{equation}
\Lambda \simeq -2 + \frac{w_g\,\kappa_{2,g} + w_l\,\kappa_{2,l}}{(w_g w_l)^2\,(\Delta N)^2}\,,
\label{eq:Lambda_correction}
\end{equation}
so that the correction grows as $(w_g w_l)^{-2}$ toward the binodals.
Along the $\tilde T = 0.6$ and $\tilde T = 0.9$ isotherms, $\Lambda$ develops a plateau across the coexistence region that approaches $-2$ with increasing system size (Fig.~\ref{fig:invariant}).
Outside the coexistence region $\Lambda$ is of order $1/N_{\rm max}$, since in a pure phase all cumulants are extensive (for the Poisson distribution $\Lambda$ vanishes identically).
The positive structures flanking the plateau lie near the binodals, where one phase becomes rare and the correction in Eq.~(\ref{eq:Lambda_correction}) becomes large.\footnote{At densities approaching the packing limit, $\langle\tilde n\rangle \to 3$, the width of $P(N)$ falls below the unit spacing of the integer multiplicities, and the cumulant ratios become dominated by discreteness: as $\tilde\mu$ grows, the system alternates between configurations concentrated on a single value of $N$, for which $\Lambda$ is large and positive, and on two adjacent values, for which it approaches the two-point bound $-2$. These structures are unrelated to the phase transition and are not shown in Figs.~\ref{fig:maps}, \ref{fig:maps2}, and~\ref{fig:invariant}.}
For $N_{\rm max}(\tilde T-1)^2 \gg 1$, Eq.~(\ref{eq:Lambda_correction}) accounts for the variation of $\Lambda$ across the plateau.
At $\tilde T = 0.9$ and $N_{\rm max} = 10^2$, where $N_{\rm max}(\tilde T-1)^2 = 1$, the peaks begin to overlap (Sec.~\ref{sec:cp}), and Eq.~(\ref{eq:Lambda_correction}) overestimates the deviation of $\Lambda$ from $-2$.

\subsection{Approach to the critical point}
\label{sec:cp}

The two-state limits of Sec.~\ref{sec:universal} require the peaks of $P(N)$ to be well separated, $\Delta N \gg \sqrt{\kappa_{2,g}},\sqrt{\kappa_{2,l}}$.
Near the critical point the two-peak asymptotics~(\ref{eq:leading_asymptotic}) fail, and $\Lambda$ is no longer independent of the coexistence criterion.
For the critical scaling analysis we use the zero-skewness locus, which continues the coexistence line through the critical region and for $\tau \equiv \tilde T - 1 > 0$ lies near the critical density.
Choosing instead the minimum of $\kappa_4/\kappa_2^2$ along the isotherm, or the equal-weights locus where it exists, changes only subleading corrections (Appendix~\ref{app:landau}).

On the zero-skewness locus near the critical point, a weight with the mean-field free energy~(\ref{eq:F_expansion}) at large volume reduces to the Landau form of mean-field finite-size scaling~\cite{Brezin:1985},
\begin{equation}
P(u) \propto \exp\left(- \zeta u^2 - u^4\right)\,,
\qquad
\zeta \propto \tau V^{1/2}\,,
\label{eq:scaling_weight}
\end{equation}
where $u \propto (n - n_c)\,V^{1/4}$.
For the vdW model $\zeta = \tau\sqrt{3N_{\rm max}}$ [Eq.~(\ref{eq:rescaling_landau})].
Away from this locus the exponent acquires a term linear in $u$ [Eq.~(\ref{eq:scaling_weight_h})], proportional to the displacement in $\tilde\mu$ from the zero-skewness value, so the chemical potential plays the role of the ordering field.

Below $T_c$ the two peaks of the Landau form~(\ref{eq:scaling_weight}) are well separated for $N_{\rm max}\tau^2 \gg 1$ [Eq.~(\ref{eq:separation_landau})] and overlap in the finite-size critical region $N_{\rm max}\tau^2 \lesssim 1$~\cite{Brezin:1985}.
The shift $\tilde T_c(N_{\rm max}) - 1 \simeq 2/(3N_{\rm max})$ of the finite-volume critical point, Eq.~(\ref{eq:Tc_asympt}), is parametrically smaller than the width $|\tau| \sim N_{\rm max}^{-1/2}$ of the finite-size critical region and enters Eq.~(\ref{eq:scaling_weight}) only through the subleading corrections.

All standardized cumulant ratios on the zero-skewness locus become functions of $\zeta$ alone in the scaling limit,
\begin{equation}
\frac{\kappa_4}{\kappa_2^2} \;\xrightarrow[\zeta\ {\rm fixed}]{N_{\rm max}\to\infty}\; \mathcal F_4(\zeta) \equiv \frac{\langle u^4\rangle}{\langle u^2\rangle^2} - 3\,,
\label{eq:F4}
\end{equation}
where the averages are taken with the distribution~(\ref{eq:scaling_weight}).
Since the skewness vanishes on this locus, $\mathcal F_4$ also describes $\Lambda$.
The function $\mathcal F_4$ increases monotonically from the two-state value $-2$ to the Gaussian value $0$.

For $\zeta \to -\infty$, $\mathcal F_4(\zeta) = -2 + 2/\zeta^2 + \mathcal O(\zeta^{-4})$ (Appendix~\ref{app:landau}).
In this well-separated regime Eq.~(\ref{eq:Lambda_correction}) at equal weights, where $\Lambda$ and $\kappa_4/\kappa_2^2$ coincide to this order, gives
\begin{equation}
\frac{\kappa_4}{\kappa_2^2}
\simeq -2 + \frac{8\,(\kappa_{2,g}+\kappa_{2,l})}{(\Delta N)^2}
\simeq -2 + \frac{2}{3N_{\rm max}\tau^2}\,,
\label{eq:kappa4_correction}
\end{equation}
where the second form, obtained with Eq.~(\ref{eq:separation_landau}), holds near the critical point and reproduces the term $2/\zeta^2$ above.
The correction to the two-state value grows as $1/\tau^2$ toward the critical point, which is the origin of the slower convergence observed in Fig.~\ref{fig:convergence}.

For $\zeta \to +\infty$, $\mathcal F_4(\zeta) = -6/\zeta^2 + \mathcal O(\zeta^{-4})$, which is the bulk grand-canonical value of $\kappa_4/\kappa_2^2$ at the critical density.
At $\zeta=0$ the scaling distribution is $P(u)\propto e^{-u^4}$, and
\begin{equation}
\mathcal F_4(0) = \frac{\Gamma(1/4)^2}{4\,\Gamma(3/4)^2} - 3 \approx -0.81\,,
\label{eq:F4_crit}
\end{equation}
the mean-field critical value~\cite{Brezin:1985}.
The sixth-order ratio $\kappa_6/\kappa_2^3$ decreases monotonically from the two-state value $16$ of Eq.~(\ref{eq:kappa4_universal}) to zero, passing through $3.74$ at $\zeta = 0$.
The scaled variance at the bulk critical point grows as $\omega \simeq 0.52\sqrt{N_{\rm max}}$ [Eq.~(\ref{eq:omega_crit})], the $\sqrt V$ growth found in Ref.~\cite{Poberezhnyuk:2020ayn} (see also Ref.~\cite{Magner:2023ptw}).

\begin{figure}
\includegraphics[width=\columnwidth]{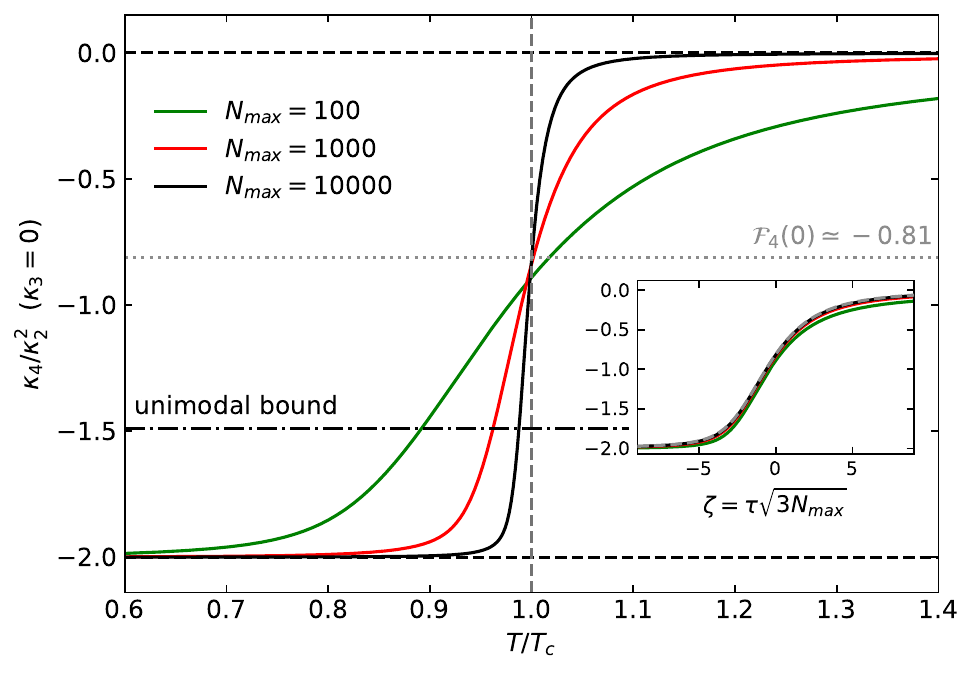}
\caption{\label{fig:cp}
Standardized kurtosis $\kappa_4/\kappa_2^2$ on the zero-skewness locus, where it coincides with $\Lambda$ of Eq.~(\ref{eq:invariant}), as a function of reduced temperature for $N_{\rm max} = 10^2$, $10^3$, and $10^4$.
The dashed lines mark the two-state value $-2$ and the Gaussian value $0$, the dash-dotted line the bound $-186/125$ for unimodal distributions~\cite{Klaassen:2000}, the dotted line the mean-field critical value $\mathcal F_4(0) \approx -0.81$ of Eq.~(\ref{eq:F4_crit}), and the vertical dashed line the bulk critical temperature $\tilde T \equiv T/T_c = 1$.
Inset: the same data as functions of the scaling variable $\zeta = \tau\sqrt{3N_{\rm max}}$ of Eq.~(\ref{eq:rescaling_landau}), together with the scaling function $\mathcal F_4(\zeta)$ of Eq.~(\ref{eq:F4}) (dashed gray curve).}
\end{figure}

Figure~\ref{fig:cp} shows $\kappa_4/\kappa_2^2$ on the zero-skewness locus as a function of $\tilde T$.
The curves rise from the two-state plateau at $-2$ toward the Gaussian value of zero, more steeply with increasing $N_{\rm max}$, as the finite-size critical region narrows.
The scaling function $\mathcal F_4$ crosses the bound $\Lambda \geq -186/125$ for unimodal distributions, cf.\ Sec.~\ref{sec:universal}, at $\zeta \approx -2.2$, i.e.\ at $N_{\rm max}\tau^2 \approx 1.6$ in the vdW model.
The scaling distribution~(\ref{eq:scaling_weight}) is bimodal for every $\zeta<0$, but this bound detects bimodality only for $\zeta\lesssim -2.2$.
The curves intersect near $\tilde T = 1$~\cite{Binder:1981} at a value slightly below the mean-field critical value.
At $\tilde T = 1$ the ratio equals $-0.89$, $-0.84$, and $-0.82$ for $N_{\rm max} = 10^2$, $10^3$, and $10^4$, approaching $\mathcal F_4(0) \approx -0.81$ with corrections that decrease as $N_{\rm max}^{-1/2}$ (Appendix~\ref{app:landau}).
In the inset the same data, shown as functions of $\zeta$, approach $\mathcal F_4(\zeta)$ with increasing $N_{\rm max}$.

The scaling variable $\tau V^{1/2}$ and the critical value $\mathcal F_4(0)$ reflect the mean-field character of the vdW model.
For a system in the universality class of the three-dimensional Ising model the scaling variable becomes $\tau L^{1/\nu}$ with $L = V^{1/3}$ and $\nu$ the correlation-length exponent.
The critical value of the ratio also changes and depends on the boundary conditions and the shape of the system~\cite{Binder:1981}, with $\kappa_4/\kappa_2^2 \approx -1.40$ for a periodic cube~\cite{deForcrand:2003vyj,Hasenbusch:2010hkh}.

\subsection{Applicability of the two-state limits}
\label{sec:applicability}

The limits~(\ref{eq:universal_ratio}) and~(\ref{eq:invariant}) rely only on the two-peak structure of $P(N)$, with peak widths small compared with the separation $\Delta N$ and with both phase weights nonvanishing.
The first condition fails near the critical point, where the peaks overlap (Sec.~\ref{sec:cp}), and the second toward the binodals, where one phase becomes rare and the correction in Eq.~(\ref{eq:Lambda_correction}) grows.
This two-peak structure is not specific to the mean-field model used here.
It is also established for finite periodic systems with short-range interactions~\cite{BorgsKotecky:1992,BorgsJanke:1992,Wilding:1995}, where the configurations between the peaks require an interface spanning the system and are suppressed exponentially in its free energy~\cite{Binder:1982}.

Heavy-ion experiments measure cumulants of the proton number in a momentum-space acceptance, and the two-state limits apply to them provided that the distribution of this number has two well-separated peaks.
In the present ensemble the two peaks are those of the particle number in a coordinate-space subvolume, which in heavy-ion collisions would correspond to the net baryon number in a region of the fireball.
They can carry over to a momentum-space acceptance if collective flow correlates the momenta of the particles with their positions~\cite{Ohnishi:2016bdf,Savchuk:2022msa,Kuznietsov:2024xyn,Kuznietsov:2025zvv}.

In addition, the fireball volume fluctuates event by event~\cite{Gorenstein:2011vq,Skokov:2012ds} and the acceptance retains only a fraction of the particles.
Their effect on $\Lambda$ follows from Eq.~(\ref{eq:Lambda_correction}) with the modified intra-peak variances and peak separation.
Small volume fluctuations independent of the phase, with relative variance $\sigma_V^2$, add $N_{g,l}^2\,\sigma_V^2$ to the intra-peak variances and shift $\Lambda$ at equal weights by $\simeq 8\sigma_V^2\,(\tilde n_g^2+\tilde n_l^2)/(\tilde n_l-\tilde n_g)^2$ to leading order in $\sigma_V^2$.
This correction does not decrease with $N_{\rm max}$ and amounts to $0.02$ and $0.04$ for a $5\%$ relative width of the volume distribution ($\sigma_V^2 = 0.0025$) at $\tilde T = 0.6$ and $0.9$, respectively.

Binomial acceptance with detection probability $q$ acts on each phase component separately, so the mixture form~(\ref{eq:bimodal}) and the limit $\Lambda\to-2$ are preserved.
Proton counting is such a selection, with $q$ including the proton fraction, if the isospin of the nucleons is randomized in the hadronic stage, as argued for $\sqrt{s_{\rm NN}}\gtrsim 10$~GeV~\cite{Kitazawa:2011wh,Kitazawa:2012at}.
The correction in Eq.~(\ref{eq:Lambda_correction}) acquires the additional term $(1-q)\langle N\rangle/[q\,(w_gw_l)^2(\Delta N)^2]$, of the same order $1/N_{\rm max}$, where $\langle N\rangle$ and $\Delta N$ refer to multiplicities before acceptance.
Its ratio to the finite-size term of Eq.~(\ref{eq:Lambda_correction}) is $(1-q)\langle N\rangle/[q\,(w_g\kappa_{2,g}+w_l\kappa_{2,l})]$, so acceptance losses can dominate the approach to $-2$ when $q$ is small or the intra-peak fluctuations are sub-Poissonian.

The two-state limits also hold for a superposition of two well-separated event classes~\cite{Bzdak:2018uhv,Bzdak:2018axe}, so by themselves they do not identify a phase transition. 
Because $\Lambda$ does not depend on the phase weights, the limit $\Lambda\to-2$ also holds when the populations of the two peaks are set by the dynamics of the collision rather than by equilibrium, as long as the peaks remain well separated.
The limit $\kappa_4/\kappa_2^2\to-2$ requires equal weights in addition.

In heavy-ion collisions the net baryon number is conserved.
This corresponds to a closed system with a fixed total particle number $N_0$, of which the observed region is a subvolume.
In a pure phase the effect of exact conservation on the cumulants is described by the subensemble acceptance method~\cite{Vovchenko:2020tsr,Poberezhniuk:2026bfv}, which keeps them extensive.
The standardized ratios then vanish at large volume and $\Lambda$ remains of order $1/N_{\rm max}$, with $\Lambda = -2/N_0$ exactly for a classical ideal gas, whose multiplicity distribution is binomial.
The method assumes a multiplicity distribution with a single peak and does not apply in the coexistence region.
There the closed system is phase-separated, and the two-state structure arises in a subvolume.
Separated into a liquid and a gas domain at the bulk binodal densities $n_l$ and $n_g$, the system has the liquid volume fraction $x_0 = (n_0 - n_g)/(n_l - n_g)$ fixed by its total density $n_0$.
A subvolume much smaller than both domains lies entirely within the liquid with probability $x_0$ and entirely within the gas with probability $1 - x_0$~\cite{Kuznietsov:2023iyu}, so its multiplicity distribution is the mixture~(\ref{eq:bimodal}) with $w_l = x_0$.
If the subvolume is also large enough for its two multiplicity peaks to be well separated, the limits~(\ref{eq:universal_ratio}) apply as functions of $n_0$.
The equal-weights values~(\ref{eq:kappa4_universal}) are approached at $n_0 = (n_g + n_l)/2$, the skewness changes sign near this density, and $\Lambda\to-2$ for all fixed $n_g < n_0 < n_l$.\footnote{The multiplicities between the two peaks come from configurations in which an interface passes through the subvolume, so that it contains both phases~\cite{Kuznietsov:2023iyu}.
Their probability is proportional to the ratio of the linear size of the subvolume to that of the domains.
At a fixed ratio the deviations from the two-state limits therefore do not decrease with the system size.}

The two-state limits hold only while the observed volume contains a single phase at a time.
The negative limit of $\kappa_4/\kappa_2^2$ at equal weights contrasts with the spatial mixed-phase treatment of Ref.~\cite{Poberezhnyuk:2020cen}, where even-order fluctuation measures are positive throughout the coexistence region.
In that treatment the system contains both phases at once, and the liquid volume fraction $x$ has a narrow distribution around its lever-rule value $x_0$, which gives cumulants proportional to $V$.
With the fluctuations of $x$ neglected, the cumulants are sums of the pure-phase contributions, and the even-order measures take the positive sign of the pure phases.
In the two-state regime the subsystem is entirely gas-like or entirely liquid-like, so $x$ takes only the values $0$ and $1$, with the same mean $x_0$.
These fluctuations give a variance proportional to $V^2$ and the Bernoulli fourth cumulant $(\Delta N)^4\xi_4^B$, which is negative when the two phases have comparable weights.

\section{Summary}
\label{sec:summary}

We studied thermodynamic properties and particle number fluctuations of a finite interacting system coupled to an infinite reservoir, using the classical vdW model as an illustration.
In a finite volume, the isotherms approach the Maxwell plateau with increasing system size, without imposing the Maxwell construction.
We defined the finite-volume coexistence locus by the equal-weights criterion and showed that the corresponding binodals converge to the bulk binodals in the thermodynamic limit.
The limits of bimodality define a finite-volume spinodal, $F''(N)=0$ for the canonical free energy $F(N)$, with a closed form in the vdW model.
Its maximum, the finite-volume critical point, is shifted from the bulk vdW one by terms of order $1/N_{\rm max}$, whose coefficients depend on the finite-$N$ form of the canonical partition function.

The exact Bernoulli decomposition of the cumulants shows that for large volumes at fixed phase weights the standardized cumulant ratios are set by these weights alone, and that on the equal-weights locus $\kappa_3/\kappa_2^{3/2} \to 0$, $\kappa_4/\kappa_2^2 \to -2$, and $\kappa_6/\kappa_2^{3} \to 16$.
The combination $\Lambda = \kappa_4/\kappa_2^2 - (\kappa_3/\kappa_2^{3/2})^2$ tends to $-2$ wherever both phases retain nonvanishing probability, independently of the coexistence criterion.
This value is the Pearson bound, attained only by two-point distributions.
While a value of $\Lambda \approx -2$ signals a two-state multiplicity distribution, it need not originate from a phase transition.
A value $\Lambda < -186/125$ excludes a unimodal distribution for sufficiently large volumes ($\kappa_2 \gg 1$), independently of the equation of state.
The two-state limits hold for $N_{\rm max}(\tilde T - 1)^2 \gg 1$, with corrections of order $1/N_{\rm max}$ that grow toward the binodals.
Closer to the critical point the peaks overlap, the weight reduces to the mean-field Landau form, and on the zero-skewness locus the plateau at $-2$ is replaced by a scaling function of $(\tilde T - 1)\sqrt{3N_{\rm max}}$, with $\kappa_4/\kappa_2^2 \approx -0.81$ at $\tilde T = 1$ in the scaling limit.

A strongly negative kurtosis reflects phase-composition fluctuations at first-order coexistence in a finite system and by itself does not indicate proximity to the critical point.
The kurtosis becomes less negative as the critical point is approached from below, where the two peaks merge.
The limiting values of the cumulant ratios and of $\Lambda$ rely only on well-separated peaks of $P(N)$ and therefore apply to first-order transitions independently of their microscopic origin, including the nuclear liquid-gas transition and the conjectured chiral/deconfinement transition in QCD at finite baryon density.
The quantitative phase diagram of Sec.~\ref{sec:coexistence} is tied to the vdW model, and the critical values of Sec.~\ref{sec:cp} to its mean-field universality class.

High baryon densities are probed by proton number fluctuation measurements at collision energies of a few GeV, by HADES~\cite{HADES:2020wpc}, the RHIC fixed-target program~\cite{STAR:2021fge}, and the future CBM experiment~\cite{Ablyazimov:2017guv}.
The proton factorial cumulants measured at $\sqrt{s_{\rm NN}}\ge 7.7$~GeV do not support a two-component (Poisson plus binomial) distribution within uncertainties~\cite{STAR:2022vlo,STAR:2025ydk}.
The published proton and net-proton cumulants for central Au+Au collisions at $\sqrt{s_{\rm NN}}$ from $2.4$ to $200$~GeV~\cite{HADES:2020wpc,STAR:2021iop,STAR:2022etb,STAR:2025zdq} give $|\Lambda| < 0.1$,
far from the two-state limit of $-2$.
Notably, this comparison applies to the measured multiplicity distributions.
Their relation to baryon number fluctuations in a spatial subvolume depends on exact global baryon-number conservation, the fraction of baryons observed as protons, and the mapping from coordinate space to the experimental momentum acceptance.
Baryon-to-proton mapping is often modeled via binomial acceptance, which preserves the limit $\Lambda \to -2$, while other effects may have a more significant impact.
In addition, the fireball volume fluctuates event by event~\cite{Gorenstein:2011vq,Skokov:2012ds}, and may shift $\Lambda$ by a correction that does not decrease with $N_{\rm max}$.
All in all, a quantitative test of the finite-volume coexistence scenario would require propagating its predicted fluctuations through these physical effects, similar to what was done in Ref.~\cite{Pihan:2026xng} in a Bayesian extraction of grand-canonical baryon-number susceptibilities from STAR data under the standard (pure-phase) scenario.

For a subvolume of a closed phase-separated system, the two-state limits apply as functions of the total density when the subvolume is small compared with both domains but large enough for its multiplicity peaks to be well separated.
This setting allows a direct test of the predicted ratios in molecular dynamics simulations of the Lennard-Jones fluid, where particle number fluctuations have so far been analyzed at second order in the coexistence region~\cite{Kuznietsov:2023iyu} and at higher orders near the critical point~\cite{Kuznietsov:2025zvv}.
The case of a finite reservoir, where global charge conservation and finite-size effects are simultaneously present~\cite{Poberezhnyuk:2020ayn} and where the present ensemble meets the subensemble acceptance method~\cite{Vovchenko:2020tsr,Poberezhniuk:2026bfv}, is left for future work.

\begin{acknowledgments}
This work was supported by the U.S. Department of Energy, Office of Science, Office of Nuclear Physics, Early Career Research Program under Award Number DE-SC0026065.
\end{acknowledgments}

\appendix

\section{Bernoulli decomposition of the cumulants}
\label{app:bernoulli}

With the valley $N_*$ and the phase weights $w_{g,l}$ of Eq.~(\ref{eq:equal_weights}), the conditional distributions $P_g(N) = P(N)/w_g$ for $N \le N_*$ and $P_l(N) = P(N)/w_l$ for $N > N_*$ (each vanishing otherwise) satisfy
\begin{equation}
P(N) \;=\; w_g\,P_g(N) + w_l\,P_l(N).
\label{eq:bimodal}
\end{equation}
Each $P_{g,l}$ is localized around its peak, with intra-peak cumulants $\kappa_{n,g}, \kappa_{n,l}$, where $\kappa_{1,g}=N_g$ and $\kappa_{1,l}=N_l$ are the conditional means of Eq.~(\ref{eq:n12_coex}). We denote
\begin{equation}
\Delta N \;\equiv\; N_l - N_g, \qquad \Delta\kappa_n \;\equiv\; \kappa_{n,l} - \kappa_{n,g},
\end{equation}
so that $\Delta\kappa_1 = \Delta N$.

With the cumulant generating functions $K_{g,l}(t) \equiv \ln\langle e^{tN}\rangle_{g,l}$ of $P_{g,l}$, the cumulant generating function of the mixture~(\ref{eq:bimodal}) is
\begin{equation}
\begin{split}
K(t) &\;\equiv\; \ln\langle e^{tN}\rangle
\;=\; \ln\!\left[w_g\,e^{K_g(t)} + w_l\,e^{K_l(t)}\right]\\
&\;=\; K_g(t) + \ln\!\left[w_g + w_l\,e^{D(t)}\right],\\
D(t) &\;\equiv\; K_l(t)-K_g(t) \;=\; \sum_{n\ge 1}\Delta\kappa_n\,\frac{t^n}{n!}\,.
\end{split}
\label{eq:cgf_decomp}
\end{equation}
The last term of $K(t)$ in Eq.~(\ref{eq:cgf_decomp}) is $K_B(D(t))$, where $K_B(s)\equiv\ln(w_g+w_l\,e^s)$ is the cumulant generating function of a Bernoulli random variable equal to $1$ with probability $w_l$ and $0$ with probability $w_g$.
Its derivatives at $s=0$ are the Bernoulli cumulants, polynomials in the weight that follow at any order from $\xi_1^B=w_l$ and the recurrence $\xi_{n+1}^B=w_gw_l\,d\xi_n^B/dw_l$,
\begin{align}
\xi_1^B(w_l) &= w_l\,, &
\xi_2^B(w_l) &= w_g w_l\,, \nonumber\\
\xi_3^B(w_l) &= w_g w_l (w_g-w_l)\,, &
\xi_4^B(w_l) &= w_g w_l (1-6 w_g w_l)\,, \nonumber\\
\xi_5^B(w_l) &= \mathrlap{w_g w_l (w_g-w_l)(1-12 w_g w_l)\,,} \nonumber\\
\xi_6^B(w_l) &= \mathrlap{w_g w_l \left[1-30\,w_g w_l(1-4 w_g w_l)\right].}
\label{eq:bernoulli_polys}
\end{align}

Applying the Faà di Bruno formula in its combinatorial form to the composition $K_B(D(t))$ in Eq.~(\ref{eq:cgf_decomp}) gives a sum over the set partitions $\pi$ of $\{1,\ldots,n\}$.
The one-block partition, $|\pi|=1$, contributes $\xi_1^B\,\Delta\kappa_n = w_l\,\Delta\kappa_n$, which combines with $\kappa_{n,g}$ into the weighted average of the intra-peak cumulants, so that
\begin{equation}
\kappa_n \;=\; w_g\,\kappa_{n,g} + w_l\,\kappa_{n,l} \;+\; \sum_{\substack{\pi\,\vdash\,\{1,\ldots,n\}\\ |\pi|\ge 2}} \xi_{|\pi|}^B(w_l)\,\prod_{A\in\pi}\Delta\kappa_{|A|}\,.
\label{eq:bernoulli_decomp}
\end{equation}
In Eq.~(\ref{eq:bernoulli_decomp}) the partition sum and the Bernoulli cumulants $\xi_n^B(w_l)$ are universal, while model dependence enters through the intra-peak cumulants $\kappa_{n,g}, \kappa_{n,l}$, the separation of the peak means $\Delta N$, and the weights $w_{g,l}$ themselves.
In the well-separated regime the $\kappa_{n,g}$ and $\kappa_{n,l}$ approach the bulk pure-phase grand-canonical cumulants~\cite{Poberezhnyuk:2020cen} with finite-volume corrections of relative order $1/N_{\rm max}$, while the effect of the truncation of $P_{g,l}$ at $N_*$ is exponentially small in $N_{\rm max}$ at fixed subcritical temperature and nonvanishing phase weights.

The lowest orders read explicitly,
\begin{align}
\kappa_1 &= w_g\,N_g + w_l\,N_l\,,
\label{eq:kappa1_explicit}\\
\kappa_2 &= w_g\,\kappa_{2,g} + w_l\,\kappa_{2,l} + w_g w_l\,(\Delta N)^2,
\label{eq:kappa2_explicit}\\
\kappa_3 &= w_g\,\kappa_{3,g} + w_l\,\kappa_{3,l} + 3 w_g w_l\,\Delta\kappa_2\,\Delta N \nonumber\\
& \quad + w_g w_l(w_g-w_l)\,(\Delta N)^3,
\label{eq:kappa3_explicit}\\
\kappa_4 &= w_g\,\kappa_{4,g} + w_l\,\kappa_{4,l} + 4 w_g w_l\,\Delta\kappa_3\,\Delta N \nonumber\\
& \quad + 3 w_g w_l\,(\Delta\kappa_2)^2 + 6 w_g w_l(w_g-w_l)\,\Delta\kappa_2\,(\Delta N)^2 \nonumber\\
& \quad + w_g w_l(1-6 w_g w_l)\,(\Delta N)^4.
\label{eq:kappa4_explicit}
\end{align}
Equation~(\ref{eq:kappa1_explicit}) has the form of the lever rule, with the phase probabilities $w_{g,l}$ in place of the volume fractions of a spatial mixed phase.

In the well-separated regime $\Delta N \gg \sqrt{\kappa_{2,g}},\sqrt{\kappa_{2,l}}$ the cumulants are dominated by the last terms of Eqs.~(\ref{eq:kappa2_explicit})--(\ref{eq:kappa4_explicit}), $\xi_n^B(w_l)\,(\Delta N)^n$.
At any order $n$ this term is obtained by keeping only the linear part $\Delta N\,t$ of $D(t)$ in Eq.~(\ref{eq:cgf_decomp}), and it is the first term of Eq.~(\ref{eq:leading_asymptotic}).
The relative corrections are of order $1/N_{\rm max}$ wherever $\xi_n^B(w_l)$ does not vanish, and the universal ratios~(\ref{eq:universal_ratio}) follow immediately.
On the equal-weights coexistence locus, $w_g=w_l=1/2$, all odd Bernoulli cumulants of order three and higher vanish, and $\xi_2^B=1/4$, $\xi_4^B=-1/8$, and $\xi_6^B=1/4$ give Eq.~(\ref{eq:kappa4_universal}).

For the alternative equal-heights criterion, $P(N_1)=P(N_2)$, the Laplace approximation gives $w_l/w_g \to \sqrt{\kappa_{2,l}/\kappa_{2,g}}$, so the limiting weights retain an asymmetry $\epsilon \equiv w_l - 1/2$ that depends on the equation of state.
The ratio $\kappa_4/\kappa_2^2$ then converges to $-2+16\epsilon^2/(1-4\epsilon^2)$, while $\kappa_3/\kappa_2^{3/2}$ converges to $-4\epsilon/\sqrt{1-4\epsilon^2}$.
In the vdW model $\epsilon\approx0.037$ at $\tilde T=0.9$ and $0.136$ at $\tilde T=0.6$, where $\kappa_4/\kappa_2^2\to-1.98$ and $-1.68$.
The combination $\Lambda$ is unaffected.

The same decomposition, written for factorial cumulants, was obtained through sixth order in Ref.~\cite{Bzdak:2018uhv}, where a superposition of two multiplicity distributions was introduced to describe two event classes in proton number fluctuations.
Equation~(\ref{eq:bernoulli_decomp}) provides the closed form at all orders.
The small-admixture regime of Ref.~\cite{Bzdak:2018uhv}, a rare low-multiplicity component with weight $\alpha\ll 1$, corresponds here to the edge of the coexistence region where the gas-like weight vanishes.
For $w_g\ll 1$ the Bernoulli cumulants reduce to $\xi_n^B \simeq (-1)^n w_g$ for $n\ge 2$.
For $w_g\gg\kappa_{2,l}/(\Delta N)^2$ this gives $\kappa_n \simeq w_g\,(-\Delta N)^n$ [cf.~Eq.~(\ref{eq:leading_asymptotic})], and the ratios $\kappa_{n+1}/\kappa_n \simeq -\Delta N$ become independent of the weight.

\section{Landau form of the weight near the critical point}
\label{app:landau}

To obtain the multiplicity distribution near the bulk vdW critical point, we expand the logarithm of the weight~(\ref{eq:w_reduced}) about $\tilde n=1$.
With $N=N_{\rm max}\tilde n/3$, Stirling's formula gives $\ln W=N_{\rm max}\,\mathcal W(\tilde n)-\tfrac12\ln(2\pi N)+\mathcal O(1/N)$, where
\begin{equation}
\mathcal W(\tilde n)
=
\frac{\tilde n}{3}\left[\ln\frac{3-\tilde n}{\tilde n} + 1 + \frac{\tilde\mu}{\tilde T}\right]
+ \frac{3\tilde n^2}{8\tilde T}
\label{eq:phi_landau}
\end{equation}
is the bulk contribution to the Landau grand potential $F(N)-\mu_0 N$ in units of $-TN_{\rm max}$.
In terms of the density deviation $\rho \equiv \tilde n - 1$, the expansion reads
\begin{equation}
\mathcal W(\tilde n) = \mathcal W(1) + h\,\rho - \frac{3}{8}\,\frac{\tau}{\tilde T}\,\rho^2 - \frac{3}{64}\,\rho^4 + \frac{3}{320}\,\rho^5 + \mathcal O(\rho^6)\,,
\label{eq:landau_expansion}
\end{equation}
with $\tau = \tilde T - 1$ and
\begin{equation}
h = \frac{1}{3}\left[\frac{\tilde\mu}{\tilde T} + \ln 2 - \frac{1}{2}\right] + \frac{3}{4\tilde T}\,.
\label{eq:h_landau}
\end{equation}
The linear coefficient vanishes at $\tilde\mu = \tilde T(1/2 - \ln 2) - 9/4$, which at $\tilde T = 1$ is the bulk vdW critical chemical potential $\tilde\mu_c = -7/4 - \ln 2$ and which coincides with the zero-skewness locus of Sec.~\ref{sec:cp} up to terms of order $\tau^2$ and $1/N_{\rm max}$.
The cubic term is absent at all temperatures, because $\tilde T$ enters Eq.~(\ref{eq:phi_landau}) only through the terms linear and quadratic in $\tilde n$ and $\mathcal W'''(1) = 0$ by the critical-point conditions.

Along coexistence just below the bulk critical point, the quadratic and quartic terms give $\mathcal W$ two maxima, at the bulk binodal densities $\rho = \pm 2\sqrt{-\tau}$ to leading order in $\tau$, with curvature $\mathcal W'' \simeq \tfrac{3}{2}\tau$ at both.
Since $d^2\ln W/dN^2 \simeq 9\mathcal W''/N_{\rm max}$, the intra-peak variances are $\kappa_{2,g} \simeq \kappa_{2,l} \simeq 2N_{\rm max}/(27|\tau|)$.
With $\Delta N \simeq \tfrac{4}{3}N_{\rm max}\sqrt{-\tau}$ this gives
\begin{equation}
\frac{(\Delta N)^2}{\kappa_{2,g}} \simeq \frac{(\Delta N)^2}{\kappa_{2,l}} \simeq 24\,N_{\rm max}\tau^2\,.
\label{eq:separation_landau}
\end{equation}

Writing
\begin{equation}
\rho = \left[\frac{64}{3N_{\rm max}}\right]^{1/4} u\,,
\qquad
\zeta = \tau\sqrt{3N_{\rm max}}\,,
\label{eq:rescaling_landau}
\end{equation}
and setting $\tilde T \to 1$ in the quadratic term brings $P \propto W$ to the form
\begin{equation}
P(u) \propto \exp\left[\left(\tfrac{64}{3}\right)^{1/4} h\,N_{\rm max}^{3/4}\,u - \zeta u^2 - u^4\right],
\label{eq:scaling_weight_h}
\end{equation}
which reduces to Eq.~(\ref{eq:scaling_weight}) for $h=0$.
At fixed $\zeta$ on the zero-skewness locus, the leading finite-size corrections to the exponent, including the contribution from $\rho^5$ in Eq.~(\ref{eq:landau_expansion}), are odd in $u$ and of order $N_{\rm max}^{-1/4}$.
Their contributions from positive and negative $u$ cancel to first order in every even moment.
The remaining density-dependent terms start at order $N_{\rm max}^{-1/2}$, including the factor $1/\tilde T$ in the quadratic term and the quadratic Stirling correction responsible for the temperature shift in Eq.~(\ref{eq:Tc_asympt}).
The even cumulant ratios therefore approach their scaling limits with corrections of relative order $N_{\rm max}^{-1/2}$, as observed in Fig.~\ref{fig:cp}.
The equal-weights locus, where it exists, and the minima of $\kappa_4/\kappa_2^2$ and $\Lambda$ along the isotherm differ from the zero-skewness locus by an ordering-field adjustment of order $N_{\rm max}^{-1/4}$ in the exponent, so the choice of locus changes the even ratios only at relative order $N_{\rm max}^{-1/2}$.

The asymptotic forms and critical values quoted in Sec.~\ref{sec:cp} follow from Eq.~(\ref{eq:scaling_weight}).
Cumulants of $N$ follow from those of $u$ through $N-N_{\rm max}/3=(N_{\rm max}/3)\,\rho$ and Eq.~(\ref{eq:rescaling_landau}).
For $\zeta \to -\infty$ the two maxima at $u = \pm\sqrt{|\zeta|/2}$ are the binodal densities above, with variances $1/(4|\zeta|)$ and separation $\sqrt{2|\zeta|}$, so that Eq.~(\ref{eq:Lambda_correction}) at equal weights gives $\mathcal F_4 \simeq -2 + 2/\zeta^2$.
For $\zeta \to +\infty$ the quartic term is a perturbation of a Gaussian of variance $1/(2\zeta)$, and first-order perturbation theory gives $\mathcal F_4 \simeq -6/\zeta^2$.
With $\kappa_2 \simeq 4N_{\rm max}/(27\tau)$ this is $\kappa\sigma^2 \simeq -8/(27\tau^3)$, the bulk grand-canonical value at the critical density, cf.\ Refs.~\cite{Vovchenko:2015uda,Poberezhnyuk:2020ayn}.
At $\zeta = 0$ one has $\langle u^k\rangle = \Gamma[(k+1)/4]/\Gamma(1/4)$ for even $k$, which give Eq.~(\ref{eq:F4_crit}) and $\kappa_6/\kappa_2^3 \approx 3.74$.
With $\kappa_1 \simeq N_{\rm max}/3$, the scaled variance at the bulk critical point is
\begin{equation}
\omega \simeq \frac{8}{3\sqrt3}\,\frac{\Gamma(3/4)}{\Gamma(1/4)}\,\sqrt{N_{\rm max}} \approx 0.52\sqrt{N_{\rm max}}\,.
\label{eq:omega_crit}
\end{equation}

\bibliography{main}

\end{document}